\pdfoutput=1
\documentclass[11pt]{article}
\usepackage[a4paper,margin=2.3cm]{geometry}
\usepackage{amsmath,amssymb}
\usepackage{graphicx}
\usepackage{booktabs}
\usepackage{array}      %
\usepackage{caption}
\usepackage[T1]{fontenc}
\usepackage[numbers,sort&compress]{natbib}
\usepackage[colorlinks=true,linkcolor=blue!50!black,citecolor=blue!50!black,urlcolor=blue!50!black]{hyperref}
\usepackage{xcolor}
\usepackage[section]{placeins}  %

\graphicspath{{./}}
\newcommand{\NCoilSetsTotal}{190\,199}
\newcommand{\NCoilSets}{187\,724}
\newcommand{\NConfigs}{3\,110}
\newcommand{\NCampaigns}{70}
\newcommand{\KappaCut}{4.05}
\newcommand{\LnormCut}{3.95}

\newcommand{\NConfigsNfpTwo}{862}

\newcommand{\NConfigsNfpThree}{1604}

\newcommand{\NConfigsNfpFour}{519}

\newcommand{\NCondRows}{eight}
\newcommand{\NCondZ}{eight}
\newcommand{\CondList}{$k_1^{\rm p95}a$, $\min L_{\nabla B}$, $\tau_g^{\rm p95}a$, $\kappa_n^{\rm p95}a$, axis excursion, concavity depth, edge mirror ratio and average triangularity}
\newcommand{\CondDPFloor}{0.063}

\newcommand{\NFeatures}{44}

\newcommand{\NOracleRep}{ten}

\newcommand{\NOracleQ}{ten}

\newcommand{\CeterisDuplicateRho}{0.82}
\newcommand{\NCluster}{six}

\newcommand{\ClusterRho}{0.55}

\newcommand{\NInsideRuns}{96}

\newcommand{\InsideBudgetMin}{2.75}
\newcommand{\InsideBudgetMax}{3.80}

\newcommand{\RecBaselineNfpFourNcSixSetA}{2.7}
\newcommand{\RecBaselineNfpFourNcFiveRelaxed}{20.1}
\newcommand{\RecBaselineNfpThreeNcFiveSetA}{3.8}
\newcommand{\RecBaselineNfpTwoNcSevenSetA}{18.2}
\newcommand{\RecBaselineNfpThreeNcSevenDemanding}{0.5}

\newcommand{\NConstraintSets}{26}

\newcommand{\AucTierTwo}{0.895}

\newcommand{\nfp}{n_{fp}}

\title{How the geometry of a QI equilibrium sets coil feasibility: learnings from a dataset of filamentary coils}
\author{%
  A. Pavone\textsuperscript{1}\thanks{Corresponding author: \texttt{andrea.pavone@ipp.mpg.de}} \and
  S. Kwak\textsuperscript{1} \and
  F. Warmer\textsuperscript{1}
}

\date{%
  \textsuperscript{1}Max-Planck-Institut f{\"u}r Plasmaphysik, Greifswald, Germany
}

\begin{document}
\maketitle

\begin{abstract}
Stellarators usually require non-planar modular coils. How the shape of the plasma
boundary sets the complexity of these coils is an open question of stellarator design,
and the answer decides whether an optimised boundary can be built. We study this
question with a dataset of filamentary coils for the quasi-isodynamic boundaries of the
\emph{ConStellaration} dataset. For each boundary we compute coil sets by constrained
optimisation, under several combinations of engineering requirements and at several
coil counts. The achieved clearances, curvature, length and field error of each coil
set, together with the geometry of the boundary surface, of its field lines and of its
magnetic axis, form one joint distribution. We express coil feasibility as the
probability of meeting a stated requirement given the geometry of the equilibrium.
The attainable clearances depend mainly on the peak curvature of the boundary, on the
geodesic torsion of its field lines and on the magnetic-gradient scale length. These
quantities are strongly correlated. Conditioned on any one other quantity, only the peak
principal curvature keeps more than half of its effect. The requirements on the coil--surface clearance and on the coil--coil
clearance act independently. The probability of meeting a requirement increases
strongly with the number of coils per half period and decreases with the number of
field periods. We turn these dependences into thresholds on boundary quantities that
the optimisation of the boundary can target. We also build a logistic model of the
same probability, with the boundary quantities, the coil design and the clearance
thresholds as inputs. The model reproduces the counted probabilities, ranks boundaries
held out of the fit, and is differentiable with respect to the boundary coefficients.
\end{abstract}

\section{Introduction}
Stellarators are toroidal devices in which external coils produce the whole
confining magnetic field. In a tokamak a large part of the field comes from the
plasma current; in a stellarator the shape of the coils produces the
three-dimensional field. A stellarator therefore runs in steady state without
disruptions, carries little or no net plasma current and is less sensitive to
magnetohydrodynamic instabilities. Quasi-isodynamic (QI) stellarators add low
neoclassical transport, a vanishing bootstrap current and good confinement of fast
particles, which makes them candidates for a fusion power plant
\cite{WarmerEfforts, goodman2023constructing, goodman2024prxenergy,
goodman2026fpp}.

The coil set must meet engineering requirements. The distance from the coils to the
plasma must leave room for the blanket, the neutron shield and the cryostat. The
distance between coils must leave room for diagnostic ports and for maintenance,
such as removing modules of the torus. The curvature and the out-of-plane bending of
the coils must stay within the bending limits of the superconducting cable. System
studies treat these requirements together \cite{WarmerEfforts, Walkowiak}.

In the usual two-stage workflow the plasma boundary is optimised first (stage one)
and the coils are found afterwards by fitting their field to the boundary (stage
two). The boundary therefore fixes the complexity of the coils before any coil is
drawn. Single-stage formulations optimise the boundary and the coils together,
coupled by a quadratic flux penalty \cite{jorge2023singlestage}, and have produced
configurations with one to three coils per half period \cite{jorge2024coils}. Most
boundaries, and all boundaries studied here, nevertheless come from the two-stage
workflow. The link between boundary geometry and coil complexity has been studied
with several methods \cite{kappel2024gradient, kappel2024complexity,
LandremanBoozeer, FrankFu, RodriguezSengupta, CoilShapesGradientWRTBoundary}.
Knowing the link allows one to predict engineering feasibility early in a design and
to steer stage-one optimisation towards boundaries that are easier to build. The
geometric quantities studied here are properties of the stage-one equilibrium alone.
Each is cheap to compute from the boundary or from the equilibrium field, and each can
be penalised in a stage-one objective function, so a quantity that predicts coil
feasibility is also a quantity that stage-one optimisation can act on. One
finding of this work is that no single geometric feature carries the link. Landreman
and Boozer~\cite{LandremanBoozeer} measure how efficiently distant coils can support
a given shape and find that this efficiency does not follow the apparent complexity
of the surface: their measure ranks a divertor shape with an X-point as efficient
despite its sharp corner. Whether this holds statistically over a large population
of QI boundaries, and which quantities keep explanatory power once their
correlations are accounted for, are questions of this paper. These studies argue
from first principles and treat a few configurations each. The exception in scale is
the QUAsi-symmetric Stellarator Repository (QUASR) \cite{quasr2024, quasr2025},
which holds several hundred thousand vacuum quasi-axisymmetric and
quasi-helically symmetric devices, each with a filamentary coil set. QUASR has been
characterised with near-axis landscape plots and principal component analysis
\cite{quasr2025}, used to relate the magnetic-gradient scale length to the
coil--plasma separation that filamentary coils need \cite{kappel2024complexity}, and
used to train a generative model of devices \cite{quasr_diffusion}.

This paper takes a data-driven approach. The \emph{ConStellaration} dataset
\cite{constellaration2025, constellaration_arxiv} of QI-like equilibria makes such a
study possible. We generate a matching dataset of filamentary coil sets with SIMSOPT
\cite{simsopt2021} and an augmented-Lagrangian constrained optimiser
\cite{gil2026prl, gil2026pre}, compute coil-feasibility and boundary-geometry
features, and estimate the relation between the two as probabilities. The estimates
are nonparametric. Each probability is a count within bands of the empirical
distribution, with no assumed form of the dependence and no distributional
assumption on the quantities; the only choices are the band partition and the tail
mass, given in Section~\ref{sec:methods}. We then fit the same probability with a
parametric model whose inputs are the boundary, the coil design and the clearance
thresholds, check the model against the counts, and show that it can be evaluated
for a boundary outside the dataset and differentiated with respect to the Fourier
coefficients of the boundary.

Three features set this study apart from the work above. First, the reasoning is
statistical. The studies above establish a mechanism on a few configurations; we
estimate relations over \NConfigs{} boundaries and \NCoilSetsTotal{} coil sets, and this
is what separates a relation from the relations correlated with it. Second, the
configuration class and the direction of the design problem differ. QUASR holds
quasi-axisymmetric and quasi-helically symmetric devices obtained by optimising the
coils directly, with the flux surfaces computed from the coil field, so no boundary
is prescribed and every device is realisable by construction. Our boundaries are
quasi-isodynamic, come from a stage-one optimisation that did not consider coils,
and are given to the coil optimiser as targets. A target can be missed, and how far
it is missed is what we measure. We also vary the requirement: each boundary
receives \NConstraintSets{} combinations of clearance, curvature and length budget,
each at several coil counts, and this variation within one boundary makes attainment
estimable as a function of the requirement. Third, the treatment is probabilistic.
We know of no study that writes coil feasibility as one joint distribution over the
achieved engineering quantities and the boundary geometry and answers design
questions by conditioning and marginalising that distribution.

Read as a whole, the paper moves from understanding to use. It starts as a fundamental
question, how the geometry of an equilibrium supports or limits coil feasibility, and
answers it statistically, establishing which geometric quantities carry information of
their own. It turns the answer into feasibility proxies, thresholds on geometric
quantities computable from the fixed-boundary equilibrium alone, which a stage-one
optimisation can target or penalise. And it ends in a probabilistic model
that captures the joint action of those quantities with the coil design and the
requirement, in one differentiable function that can enter a stage-one optimisation
directly.

The paper is organised as follows. Section~\ref{sec:dataset} describes the
ConStellaration dataset and the generation of the coil dataset.
Section~\ref{sec:features} defines the boundary-geometry and equilibrium features.
Section~\ref{sec:methods} describes the statistical method. Section~\ref{sec:results}
presents the results. Section~\ref{sec:oracle} fits the model of the attainment
probability and tests it against the counts and on five published configurations.
Section~\ref{sec:guidance} turns the results into design guidance, and
Section~\ref{sec:discussion} discusses limitations and outlook.

\section{Dataset}\label{sec:dataset}

The dataset pairs each stage-one equilibrium with the coil sets computed for it under
the different engineering requirements, and its variables describe either the
equilibrium or a coil set. The variables of a coil set are the requirement it was
given and the figures of merit it achieved: the clearances, the curvature, the length
and the field error. The variables of an equilibrium are the differential geometry of
its boundary surface, the geometry of its field lines and of its magnetic axis, and
the stage-one scalars, the figures of merit released with the ConStellaration dataset. The Fourier coefficients
of the boundaries and of the coils are stored and released with the dataset, but the
analysis of this paper uses only the features derived from them. This section
describes the equilibria, the computation of the coil sets and the variables of a
coil set; Section~\ref{sec:features} defines the features of an equilibrium.

\subsection{Stage-one vacuum equilibria from the ConStellaration dataset}
The plasma boundaries of this study come from the \emph{ConStellaration} dataset
\cite{constellaration2025, constellaration_arxiv}, released by Proxima Fusion on
HuggingFace. The dataset holds about a hundred thousand configurations at field
periodicities $\nfp=1$--5, several thousand of which are QI equilibria with a
stabilising vacuum well, $W>0$. We select the boundaries with $W>0$ and $\nfp=2$--5,
generate coil sets for each of them under several engineering requirements, and
study the relation between coil feasibility and the boundary and equilibrium
features within this population. Table~\ref{tab:population} gives its size and
provenance per periodicity.

\begin{table}[ht]
\centering
\caption{The population used in the analysis: ConStellaration boundaries with a
positive vacuum well and $\nfp=2$--5 that are the output of a stage-one optimisation,
with the stage-one provenance split. Indented rows give the equilibrium solver and,
within DESC, the initial guess; in brackets the percentage of the configurations at
that $\nfp$.}
\label{tab:population}
\small
\begin{tabular}{l rrrr r}
\toprule
 & $n_{fp}=2$ & $n_{fp}=3$ & $n_{fp}=4$ & $n_{fp}=5$ & total \\
\midrule
configurations & 862 & 1604 & 519 & 125 & 3110 \\
\addlinespace
\quad DESC & 819 (95) & 40 (2) & 506 (97) & 119 (95) & 1484 \\
\quad\quad near-axis seed & 534 (62) & 36 (2) & 260 (50) & 66 (53) & 896 \\
\quad\quad quasi-poloidal seed & 285 (33) & 4 (0) & 246 (47) & 53 (42) & 588 \\
\quad VMEC++ & 43 (5) & 1564 (98) & 13 (3) & 6 (5) & 1626 \\
\bottomrule
\end{tabular}

\end{table}

The dataset contains two families of equilibria that differ sharply in geometry. The
\emph{seed} configurations are the initial guesses of the stage-one optimisation,
generated with a near-axis expansion (NAE) or a quasi-poloidal heuristic. The
\emph{optimised} boundaries are the output of that optimisation, carried out with
DESC or VMEC++ and targeting the edge rotational transform, the maximum elongation,
the QI residual and the aspect ratio; details are given in
\cite{constellaration_arxiv}. A seed contains only the poloidal Fourier modes
$m\le1$, so every cross-section at constant toroidal angle is an exact ellipse whose
elongation, orientation and centre vary along the torus. An optimised boundary
carries poloidal and toroidal mode numbers up to four. 
Because they are so much simpler, almost all seeds admit a
feasible coil set, against about half of the optimised boundaries, which leaves
little variation to explain. For both reasons the rest of this paper considers only
the \NConfigs{} optimised boundaries.

A VMEC equilibrium is available in ConStellaration for
all but a few per cent of the boundaries; it is needed only for the field-line and
magnetic-axis features of Section~\ref{sec:features}, which are missing for the
others.

\subsection{Coil model and optimisation}\label{sec:coilopt}
Each coil is a one-dimensional filament in SIMSOPT \cite{simsopt2021}, represented
in Cartesian coordinates by three Fourier series in one curve parameter $t\in[0,1)$
(SIMSOPT's \texttt{CurveXYZFourier}),
\begin{equation}
  \mathbf{r}(t) = \mathbf{c}_0 + \sum_{m=1}^{M}
  \left[\mathbf{c}_m\cos(2\pi m t) + \mathbf{s}_m\sin(2\pi m t)\right],
  \qquad \mathbf{c}_m,\,\mathbf{s}_m\in\mathbb{R}^3,
\end{equation}
with $M=7$ modes and 200 quadrature points per coil. Only the $n_c$ base coils of
one half period are optimised; the full coil set follows from stellarator symmetry
and field-period symmetry. The optimisation uses the augmented-Lagrangian method of
\cite{gil2026prl, gil2026pre}, with inequality constraints on
\begin{enumerate}
  \item the total length of the base coils, $L\le L_{\rm target}$, with
        $L_{\rm target}=(1+\mathrm{ltr})\,2\pi(a+d_{cs})\,n_c$: the length of $n_c$
        circles of radius $a+d_{cs}$ plus a fractional headroom ltr;
  \item the maximum curvature along the coils, $\kappa\le k_{\max}$;
  \item the minimum distance between a coil and the boundary, $\ge d_{cs}$;
  \item the minimum distance between two coils, $\ge d_{cc}$;
  \item the field error, the normalised squared flux through the boundary.
\end{enumerate}
Here $a$ is the minor radius of the boundary and $n_c$ the number of base coils per
half period.

\paragraph{Initial guess.} Every optimisation starts from $n_c$ planar circular
coils per half period, centred on the magnetic axis at the equally spaced toroidal
angles $\varphi_i=(i+\tfrac12)\,\pi/(\nfp n_c)$, $i=0,\dots,n_c-1$, each in the plane
perpendicular to the axis tangent at its centre. The radius of the circles starts at
$a+d_{cs}$ and is increased in steps of one per cent until the minimum coil--surface
distance reaches $d_{cs}$. The length target is referred to the circles of radius
$a+d_{cs}$ before this increase. Configurations without a magnetic axis in the
dataset start from equally spaced circular coils around the major radius. The
Fourier order of the coils is then raised from 5 to 7 in three steps, and the state
of the augmented-Lagrangian method is carried from one order to the next.

The boundary is represented on a $32\times32$ grid over one half period, the same
grid on which all surface and equilibrium fields of Section~\ref{sec:features} are
evaluated.

\subsection{Features of the coil sets}\label{sec:achieved}
Each optimisation returns a coil set described by its requirement, $d_{cs}^{\rm req}$,
$d_{cc}^{\rm req}$, $k_{\max}$, ltr and $n_c$, and by five achieved quantities: the
minimum coil--surface distance $d_{cs}$, the minimum coil--coil distance $d_{cc}$,
the maximum curvature $\kappa$, the total length $L$ of the base coils, and the field
error $\langle|\mathbf{B}\cdot\mathbf{n}|/|\mathbf{B}|\rangle$.
Section~\ref{sec:methods} treats the five achieved quantities and the boundary
geometry as one joint distribution; the requirement is recorded with them and enters
the model of Section~\ref{sec:oracle} as an input. All five are made dimensionless
with the minor radius, the length with $2\pi a\,n_c$.

The field error is evaluated on the boundary grid as
\begin{equation}
  \langle|\mathbf{B}\cdot\mathbf{n}|/|\mathbf{B}|\rangle
  = \frac{1}{N}\sum_{i=1}^{N}\frac{|\mathbf{B}_i\cdot\mathbf{N}_i|}{|\mathbf{B}_i|\,A},
\end{equation}
with $\mathbf{N}$ the unnormalised surface normal and $A$ the surface area, so that
the sum is the area-weighted mean of $|\mathbf{B}\cdot\hat{\mathbf n}|/|\mathbf{B}|$.
The clearances and the curvature are the minimum and the maximum over the coil set,
evaluated on the coil and boundary grids.

Not every boundary is reconstructed accurately by its coil set. We therefore count a
coil set as feasible only if its field error is below $5\times10^{-3}$. The fidelity
of a reconstruction is properly established by a free-boundary equilibrium solve and
by Poincar\'e plots of the flux surfaces of the coil field, which may or may not be
nested. Running and validating such a pipeline for every configuration is beyond the
scope of a dataset study, and the field-error threshold stands in for it.

The engineering requirements are grouped in families of constraint sets
(Table~\ref{tab:families}). Within each set we vary the number of base coils per
half period $n_c$ and the length headroom ltr, which gives \NCampaigns{} stage-two
optimisation campaigns in total, listed in Appendix~\ref{app:sets},
Table~\ref{tab:sets}. Because the length target is referred to circles of radius
$a+d_{cs}$, a larger coil--surface clearance also allows a longer coil: in units of
$2\pi a\,n_c$ the length budget is $(1+\mathrm{ltr})(1+d_{cs}/a)$, so set~C, which
has the largest clearances, also has the largest length budget of the three sets. Each set is a package of requirements, and a
comparison between sets varies several requirements at once. 

\begin{figure}[t]
\centering
\includegraphics[width=\textwidth]{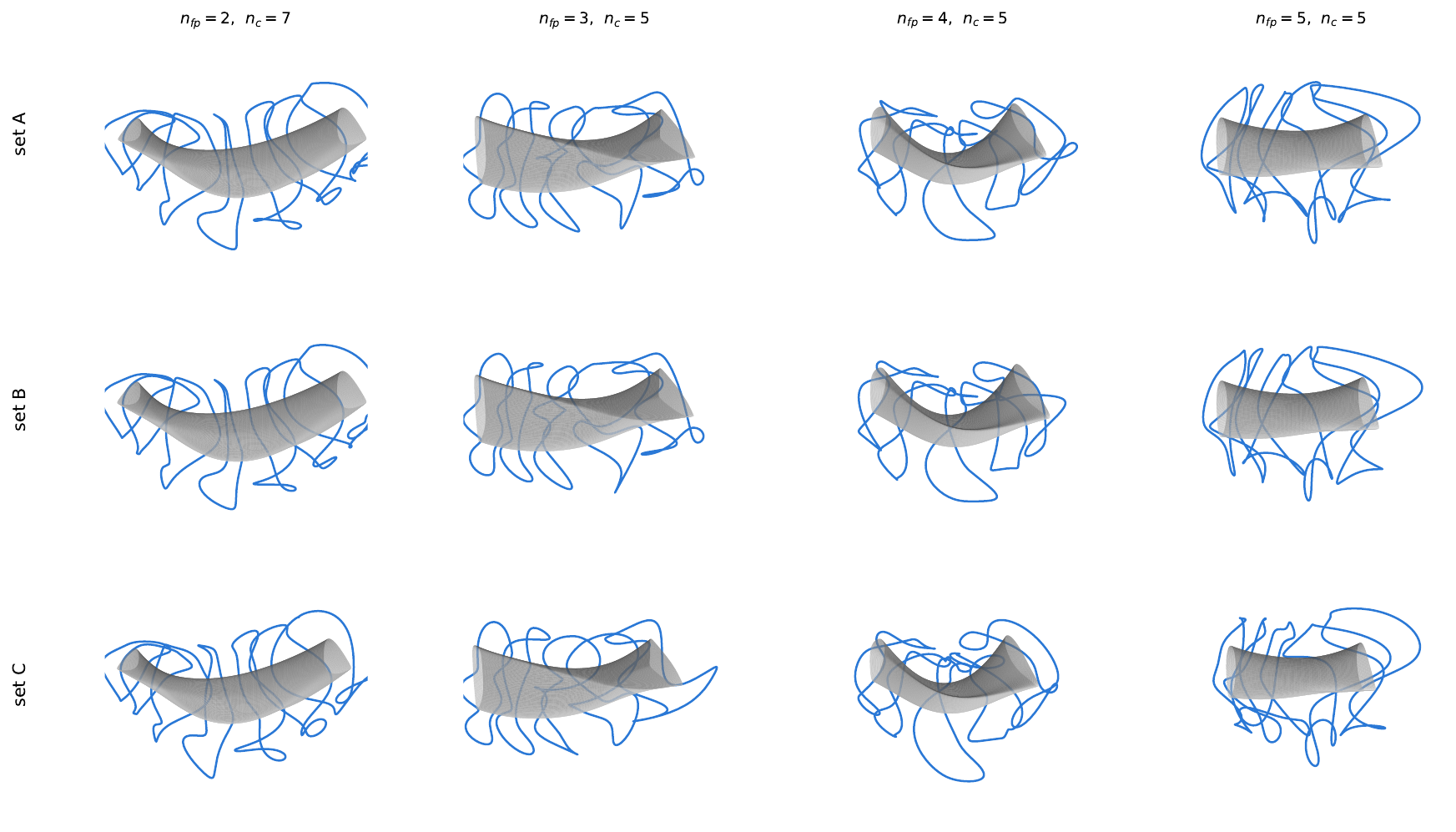}
\caption{Boundary and coil set over one half period, for one configuration per $\nfp$
(columns) under the three constraint sets of Table~\ref{tab:families} (rows).
Within a column the three campaigns share the number of base coils per half period
$n_c$, and the boundary is the same: it is drawn from the configurations coil-feasible
in all three, taking the one with the median aspect ratio among them, so that a column
isolates the effect of the engineering requirements.
Configurations and $n_c$ differ between columns: $\nfp=2$ is shown with $n_c=7$, since
with five coils per half period hardly any $\nfp=2$ boundary reaches the clearances
(Section~\ref{sec:attainable}).}
\label{fig:gallery}
\end{figure}

Figure~\ref{fig:gallery} shows the boundary and the optimised coil set under each of
three sets, for one configuration per periodicity. Within a column the boundary
and $n_c$ are the same, so the differences down a column are due to the engineering
requirements alone.

\begin{table}[ht]
\centering
\caption{Constraint sets. Minimum coil--surface distance $d_{cs}$, minimum coil--coil
distance $d_{cc}$ and maximum coil curvature $k_{\max}$, in units of the boundary minor
radius $a$; the length headrooms ltr run and the resulting budgets per coil
$L_{\rm target}/(2\pi a\,n_c)=(1+\mathrm{ltr})(1+d_{cs}/a)$; and the numbers of base
coils per half period $n_c$, periodicities covered and campaigns. The text refers to
the sets A, B and C. A row without a letter differs from the lettered set with the
same $d_{cs}$ only in $d_{cc}$, and set~C appears at two curvature limits.
Appendix~\ref{app:sets} lists every combination separately.}
\label{tab:families}
\begin{tabular}{c ccc l l l c c}
\toprule
set & $d_{cs}/a$ & $d_{cc}/a$ & $k_{\max}\,a$ & ltr & budget & $n_c$ & $\nfp$ & campaigns \\
\midrule
-- & 0.83 & 0.17 & 3 & 0.6, 0.7 & 2.93, 3.11 & 5, 6 & 2--5 & 4 \\
A & 0.83 & 0.25 & 2.5 & 0.6, 0.9 & 2.93, 3.48 & 5, 6 & 2--5 & 4 \\
A & 0.83 & 0.25 & 3 & 0.5--0.9 & 2.75--3.48 & 5--8 & 2--5 & 19 \\
A & 0.83 & 0.25 & 3.5 & 0.6, 0.9 & 2.93, 3.48 & 5, 6 & 2--5 & 4 \\
A & 0.83 & 0.25 & 4 & 0.6, 0.9 & 2.93, 3.48 & 5, 6 & 2--5 & 4 \\
-- & 0.83 & 0.33 & 3 & 0.7 & 3.11 & 5--7 & 2--5 & 3 \\
B & 1.00 & 0.17 & 3 & 0.6--0.9 & 3.20--3.80 & 4--8 & 2--5 & 8 \\
-- & 1.00 & 0.25 & 3 & 0.6, 0.7 & 3.20, 3.40 & 5, 6 & 2--5 & 4 \\
-- & 1.00 & 0.33 & 3 & 0.7 & 3.40 & 5--7 & 2--5 & 3 \\
-- & 1.17 & 0.25 & 3 & 0.7 & 3.69 & 5--7 & 2--5 & 3 \\
C & 1.17 & 0.33 & 2 & 0.6--0.8 & 3.47--3.91 & 5--8 & 2--5 & 11 \\
C & 1.17 & 0.33 & 3 & 0.7 & 3.69 & 5--7 & 2--5 & 3 \\
\bottomrule
\end{tabular}

\end{table}

Table~\ref{tab:coilside} lists every coil-side variable recorded with a coil set:
the requested quantities, which are the inputs of a campaign, and the achieved
quantities, which are its outcomes.

\begin{table}[ht]
\centering
\caption{Coil-side variables of the dataset. Requested quantities take the values of
the campaign grid (Table~\ref{tab:families}); achieved quantities are summarised over
the \NCoilSetsTotal\ coil sets. The optimiser saturates the curvature and the length,
so both sit at their requested value in most coil sets; the field error is the
quantity on which feasibility is cut, at $5\times10^{-3}$.}
\label{tab:coilside}
\small
\begin{tabular}{l >{\raggedright\arraybackslash}p{0.30\textwidth} >{\raggedright\arraybackslash}p{0.36\textwidth}}
\toprule
symbol & meaning & values \\
\midrule
\multicolumn{3}{l}{\textit{requested, the inputs of a campaign}} \\
$d_{cs}^{\rm req}/a$ & minimum coil--surface distance & 0.83, 1.00, 1.17 \\
$d_{cc}^{\rm req}/a$ & minimum coil--coil distance & 0.17, 0.25, 0.33 \\
$k_{\max}\,a$ & maximum coil curvature & 2--4 \\
ltr & length headroom over $2\pi(a+d_{cs})\,n_c$ & 0.5--0.9 \\
$L_{\rm target}/(2\pi a\,n_c)$ & length budget per coil, $(1+\mathrm{ltr})(1+d_{cs}/a)$ & 2.75--3.91 \\
$n_c$ & base coils per half period & 4--8 \\
\addlinespace\multicolumn{3}{l}{\textit{achieved, the outcomes}} \\
$d_{cs}/a$ & minimum coil--surface distance & mean 0.60, p05--p95 0.01--1.05 \\
$d_{cc}/a$ & minimum coil--coil distance & mean 0.37, p05--p95 0.03--1.39 \\
$\kappa\,a$ & maximum coil curvature & at the requested bound (93\% within 2\%) \\
$L_{\rm norm}=L/(2\pi a\,n_c)$ & base-coil length per coil & at the budget (82\% within 2\%) \\
$\langle|\mathbf B\cdot\mathbf n|/|\mathbf B|\rangle$ & field error & mean 0.043, p05--p95 0.001--0.237 \\
\bottomrule
\end{tabular}

\end{table}

\section{Features of the stage-one equilibria}\label{sec:features}

The features of an equilibrium are properties of its boundary surface, of the field
lines on it and of its magnetic axis, together with the stage-one scalars of
the ConStellaration dataset. They are equilibrium quantities, identical across
campaigns, and lengths are made dimensionless with the minor radius $a$. The analysis
uses \NFeatures\ of them, listed in Table~\ref{tab:features} and defined in this
section. Later in the text the features are also called predictors, because the
analysis asks how well each of them predicts attainment. A field $f$ given pointwise
on the boundary is reduced to scalars with the
area elements $\mathrm{d}A_i$ of the half-period grid of Section~\ref{sec:coilopt}:
its area-weighted mean and its area-weighted percentiles,
\begin{equation}
  \langle f\rangle=\frac{\sum_i f_i\,\mathrm{d}A_i}{\sum_i \mathrm{d}A_i},\qquad
  f^{\rm p}=\min\Big\{x:\;\frac{\sum_{i:\,f_i\le x}\mathrm{d}A_i}{\sum_i\mathrm{d}A_i}
  \ge\frac{p}{100}\Big\},
  \label{eq:reductions}
\end{equation}
so that $f^{\rm p95}$ is the value exceeded on $5\%$ of the surface area. Percentiles
replace the maximum and the minimum because an extreme on the grid is a single point
and depends on the resolution, whereas a percentile does not.

\begin{table}[ht]
\centering
\caption{The \NFeatures\ equilibrium quantities of the analysis. A row lists a quantity
with its reductions, \eqref{eq:reductions}: $\langle\cdot\rangle$ the area-weighted
mean, p05 and p95 the 5th and 95th area-weighted percentiles. Lengths are in units
of the minor radius $a$.}
\label{tab:features}
\small
\begin{tabular}{>{\raggedright\arraybackslash}p{0.40\textwidth} >{\raggedright\arraybackslash}p{0.52\textwidth}}
\toprule
symbol & meaning \\
\midrule
\addlinespace\multicolumn{2}{l}{\textit{Stage-one scalars \cite{constellaration_arxiv}}} \\
aspect ratio & aspect ratio \\
max. elongation & maximum elongation of the cross-section \\
average triangularity & average triangularity \\
axis $\iota/n_{fp}$, edge $\iota/n_{fp}$ & rotational transform per field period, on the axis and at the edge \\
axis mirror ratio, edge mirror ratio & mirror ratio of $|B|$, on the axis and at the edge \\
vacuum well & vacuum magnetic well \\
QI residual & QI residual, the departure from quasi-isodynamicity \\
$\min L_{\nabla B}$ & minimum normalised magnetic-gradient scale length \\
flux compression & flux compression in regions of bad curvature \\
\addlinespace\multicolumn{2}{l}{\textit{Surface differential geometry}} \\
$\langle H\rangle a$, $H^{\rm p05}a$, $H^{\rm p95}a$ & mean curvature \\
$\langle|K|\rangle a^2$, $K^{\rm p05}a^2$, $K^{\rm p95}a^2$ & Gaussian curvature; the mean is of $|K|$ \\
$\langle k_1\rangle a$, $k_1^{\rm p05}a$, $k_1^{\rm p95}a$ & larger principal curvature, the least convex direction \\
$\langle k_2\rangle a$, $k_2^{\rm p05}a$, $k_2^{\rm p95}a$ & smaller principal curvature, the poloidal direction \\
\addlinespace\multicolumn{2}{l}{\textit{Cross-section concavity}} \\
concave area fraction, concavity depth, $\kappa_\theta^{\rm p95}a$ & poloidal normal curvature $\kappa_\theta$: area fraction with $\kappa_\theta>0$, depth $\langle\max(0,\kappa_\theta a)\rangle$, p95 \\
inward bending area fraction, inward bending depth, $\kappa_\perp^{\rm p95}a$ & transverse normal curvature $\kappa_\perp$: area fraction with $\kappa_\perp>0$, depth, p95 \\
\addlinespace\multicolumn{2}{l}{\textit{Field-line geometry on the boundary}} \\
$\langle\tau_g\rangle a$, $\tau_g^{\rm p95}a$ & geodesic torsion of the field lines \\
$\langle\kappa_n\rangle a$, $\kappa_n^{\rm p05}a$, $\kappa_n^{\rm p95}a$ & normal curvature of the field lines \\
$\langle\kappa_g\rangle a$, $\kappa_g^{\rm p95}a$ & geodesic curvature of the field lines \\
$\langle\kappa_B\rangle a$, $\kappa_B^{\rm p95}a$ & curvature of the field lines \\
\addlinespace\multicolumn{2}{l}{\textit{Magnetic axis}} \\
axis $\kappa$ at $B_{\rm min}$, axis $\kappa$ at $B_{\rm max}$ & curvature of the axis at the minimum and the maximum of $|B|$ on it \\
axis $\tau$ at $B_{\rm min}$, axis $\tau$ at $B_{\rm max}$ & torsion of the axis at the same two points \\
axis $\langle|B|\rangle$ & mean $|B|$ along the axis \\
axis excursion & axis excursion, $L\,n_{fp}/(2\pi R)$ \\
\bottomrule
\end{tabular}

\end{table}

\paragraph{Stage-one scalars.} The scalar figures of merit that stage-one optimisation
typically targets or constrains, taken here from the ConStellaration dataset, which calls
them equilibrium field metrics \cite{constellaration_arxiv}: the aspect ratio
$A$, the maximum elongation, the average triangularity, the rotational transform per
field period on the axis and at the edge, the mirror ratio of $|B|$ on the axis and
at the edge, the vacuum well $W$, the QI residual, the minimum normalised
magnetic-gradient scale length $\min L_{\nabla B}$, and the flux compression in
regions of bad curvature.

\paragraph{Surface differential geometry.} From the first and second fundamental
forms of the boundary, which SIMSOPT provides, we compute the mean curvature $H$, the
Gaussian curvature $K$ and the principal curvatures $k_1\ge k_2$. Curvatures are
signed with the outward normal, so that a convex torus has $H<0$. On a circular torus
$k_2=-1/a$ is the poloidal curvature and $k_1$ the much weaker toroidal curvature. On
the boundaries of this dataset $\langle k_2\rangle$ stays close to $-1/a$ and
$\langle k_1\rangle$ close to zero, so $k_2$ remains the strongly convex poloidal
direction and $k_1$ is the direction of least convexity, positive wherever the
surface is indented in any direction. Its percentile $k_1^{\rm p95}$ is therefore the
value of $k_1$ on the most indented $5\%$ of the surface, whatever direction the
indentations run in; it will be the leading predictor of Section~\ref{sec:results}.

\begin{figure}[t]
\centering
\includegraphics[width=\textwidth]{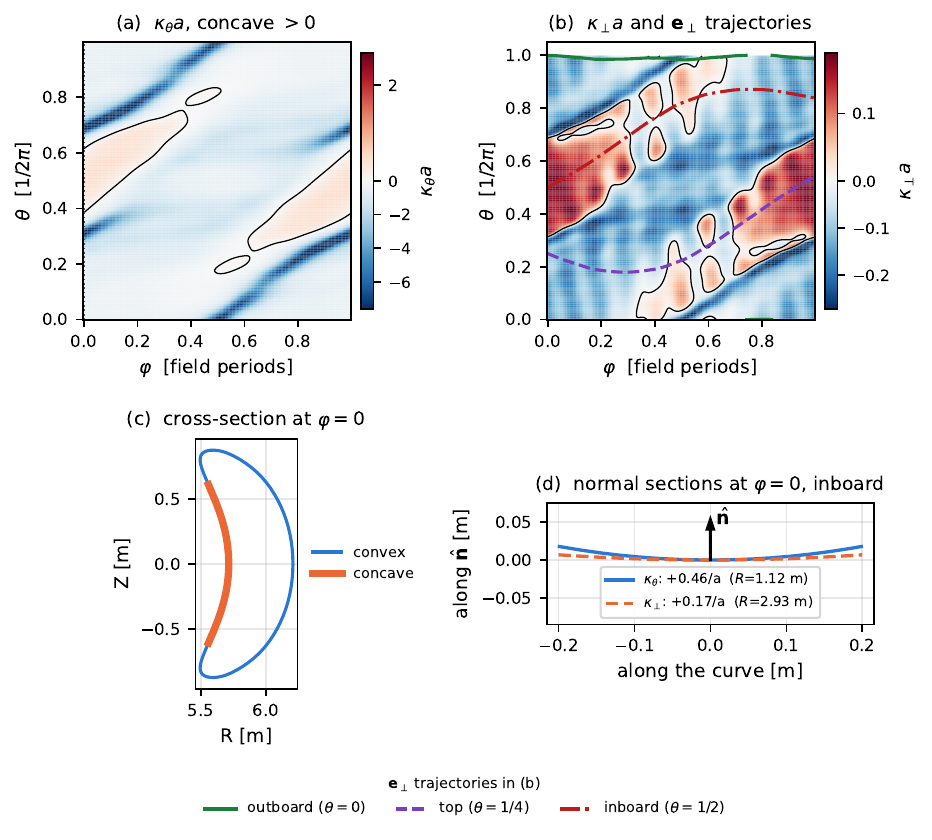}
\caption{Both normal curvatures on the W7-X standard configuration, one field period.
(a) $\kappa_\theta a$ over $(\varphi,\theta)$; black lines mark the zero level.
(b) $\kappa_\perp a$ with three integral curves of $\mathbf e_\perp$, which are not
$\theta=\mathrm{const}$ lines. (c) The cross-section at $\varphi=0$, with the concave
arcs ($\kappa_\theta>0$) highlighted. (d) Both normal sections through the inboard point
at $\varphi=0$, as displacement along the outward surface normal. Both curvatures are
inward there, but $\kappa_\perp$ is the gentler by a factor $2.6$ and bends on the
major-radius scale rather than the minor one.}
\label{fig:w7x}
\end{figure}

\paragraph{Cross-section concavity.} We define two measures of concavity from the
normal curvature along two orthogonal tangent directions tied to the poloidal
cross-sections. The normal curvature along a unit tangent $\hat{\mathbf e}$ is the
normal component of the rate at which $\hat{\mathbf e}$ turns as one moves along it,
\begin{equation}
  \kappa_n(\hat{\mathbf e}) = \hat{\mathbf n}\cdot
  \big[(\hat{\mathbf e}\cdot\nabla)\,\hat{\mathbf e}\big].
  \label{eq:kappa-n}
\end{equation}
The two directions are
\begin{equation}
  \hat{\mathbf e}_\theta = \frac{\mathbf r_\theta}{|\mathbf r_\theta|}, \qquad
  \hat{\mathbf e}_\perp = \hat{\mathbf n}\times\hat{\mathbf e}_\theta,
  \label{eq:directions}
\end{equation}
where $\mathbf r_\theta=\partial\mathbf r/\partial\theta$ is the tangent to the
cross-section of the boundary at fixed cylindrical angle $\varphi$. The direction
$\hat{\mathbf e}_\theta$ runs along the cross-section and $\hat{\mathbf e}_\perp$,
its orthogonal complement in the tangent plane, runs across the cross-sections;
$\hat{\mathbf e}_\perp$ is in general not parallel to the toroidal coordinate
direction $\partial\mathbf r/\partial\varphi$. Neither direction depends on how the
poloidal angle $\theta$ is parametrised, since $\hat{\mathbf e}_\theta$ is the unit
tangent of the cross-section curve. Both normal curvatures are evaluated from the
fundamental forms. $\kappa_\theta=\kappa_n(\hat{\mathbf e}_\theta)$ is the curvature
of the cross-section contour: a circular torus has $\kappa_\theta=-1/a$ everywhere,
and $\kappa_\theta>0$ marks an inward indentation of the cross-section.
$\kappa_\perp=\kappa_n(\hat{\mathbf e}_\perp)$ is the curvature across the
cross-sections and measures toroidal and helical bending; on a circular torus it is
$-1/(R+a)$ on the outboard side and $+1/(R-a)$ on the inboard side. From each of the
two curvatures we form three features: the area fraction with $\kappa>0$, the depth
$\langle\max(0,\kappa a)\rangle$, and the percentile p95 of $\kappa a$.
Figure~\ref{fig:w7x} shows both curvatures on the W7-X standard configuration, together
with the direction field $\hat{\mathbf e}_\perp$, whose integral curves are not
coordinate lines. Appendix~\ref{app:geometry} gives both curvatures,
and the geodesic torsion of the next paragraph, as contractions of the fundamental
forms, with the SIMSOPT calls that supply them.

\paragraph{Field-line geometry.} From the VMEC equilibrium we compute the geometry
of the magnetic field lines on the boundary: their normal curvature $\kappa_n$, which
is \eqref{eq:kappa-n} along the field direction; their geodesic curvature
$\kappa_g$, the tangential component of the same rate of turning; their total
curvature $\kappa_B=(\kappa_n^2+\kappa_g^2)^{1/2}$; and their geodesic torsion
$\tau_g$, the rate at which the surface normal rotates about the field direction
along the line. The geodesic torsion is the field-line quantity used most in the
following sections.

\paragraph{Magnetic axis.} The curvature $\kappa$ and the torsion $\tau$ of the
magnetic axis are recorded at the points of minimum and maximum $|B|$ on the axis. At
these points the near-axis construction of QI fields constrains the shape of the
axis, and the near-axis QI database of Rodr\'iguez and Plunk
\cite{rodriguez2026naeqi} characterises its configurations there. We also record the
mean field strength along the axis and the axis excursion $L\,\nfp/(2\pi R)$, the
length of the axis per field period relative to that of a circular axis with the same
major radius. The excursion measures how far the axis departs from a planar circle,
in and out of the mid-plane, and equals one for a planar circle. Unlike the torsion,
which is singular where the curvature of the axis vanishes, it is bounded.

\section{Methods}\label{sec:methods}

\subsection{The joint distribution of equilibria and coil geometry}
Each sample of the dataset is a coil set together with the equilibrium it was computed
for and the requirement it was computed under. Every sample is one draw from the joint
distribution of the achieved coil geometry, the equilibrium and the requirement,
\begin{equation}
  p\big(d_{cs},\,d_{cc},\,\kappa,\,L,\,\langle|\mathbf B\cdot\mathbf n|/|\mathbf B|\rangle,\;
        X_1,\dots,X_p,\;\nfp,\;\mathbf r\big),
  \label{eq:joint}
\end{equation}
with the achieved clearances and curvature made dimensionless with the minor radius
$a$ and the length with $2\pi a\,n_c$. The $X_1,\dots,X_p$ and the periodicity $\nfp$
together represent the equilibrium. Throughout this paper the $X_j$ are the
$p=\NFeatures$ equilibrium quantities of Section~\ref{sec:features}: surface
differential geometry and cross-section concavity, field-line geometry, the magnetic
axis and the stage-one scalars. The requirement
$\mathbf r=(n_c,\,d_{cs}^{\rm req}/a,\,d_{cc}^{\rm req}/a,\,\mathrm{ltr},\,k_{\max}a)$
is the input of the optimisation, not an outcome; the number of coils $n_c$ in
particular is a choice. The dataset holds \NCoilSetsTotal\ samples over \NConfigs\
configurations.

Every question in this paper is obtained from \eqref{eq:joint} by three operations,
each applicable to any of its variables. \emph{Marginalising} a variable integrates
it out against its distribution in the dataset, $p(y)=\int p(y,z)\,\mathrm{d}z$, with
every configuration given equal weight (Appendix~\ref{app:estimation}). Marginalising
the predictors gives what is attainable at all as a function of the requirement, and
marginalising the requirement $\mathbf r$ pools the campaigns. \emph{Conditioning}
fixes a variable, $p(y\mid z)=p(y,z)/p(z)$. Conditioning on one or more predictors
asks what an equilibrium of given geometry permits, and conditioning on $\mathbf r$
asks it for a given coil design. \emph{Joining} takes two or more variables together
as one event, written with a comma as in $P(d_{cs}/a\ge c_1,\;d_{cc}/a\ge c_2)$.
Joining two clearance thresholds gives the attainable region in the plane of the two
clearances.

The probability used most in the following is that of a requirement box,
\begin{equation}
  P\big(d_{cs}/a\ge c_1,\; d_{cc}/a\ge c_2,\;
       \langle|\mathbf B\cdot\mathbf n|/|\mathbf B|\rangle\le c_3 \;\big|\; X\in\mathcal B\big),
  \label{eq:box}
\end{equation}
in probability points, where $\mathcal B$ is a set of values of the predictors, a band
of one predictor or their whole range, and the thresholds $\mathbf c=(c_1,c_2,c_3)$
are chosen by the reader. We call a configuration \emph{feasible} at a given
$\mathbf c$ when at least one of its coil sets lies inside the box. Curvature and
length do not enter \eqref{eq:box}, for two different reasons. Both constraints are
active. The optimiser uses the whole allowance it is given, so nearly every coil set
ends at the requested curvature and length (Table~\ref{tab:coilside}), and neither
achieved quantity varies continuously. The curvature limit takes a few discrete values
across the campaigns, and it varies independently of the clearances only in the
curvature sweep of Section~\ref{sec:tradeoff}, so it enters as a conditioning level
and not as an axis of the box. The length budget was swept more finely, within set~A
at fixed clearances and curvature, so the achieved length could stand beside the
clearances in \eqref{eq:box}. We leave it out to bound the study, and because the two
are requirements of different kinds. The clearances follow from the reactor design,
the length mainly from cost. The clearances and the field error are the quantities
the optimiser does not saturate. The achieved clearance is typically well below the
requested one (Table~\ref{tab:coilside}), so what a coil set attains in them is set
by the equilibrium.

Every probability below is conditioned on $\kappa a\le\KappaCut$ and
$L_{\rm norm}\le\LnormCut$, also where the formulas omit the two. These are the
largest curvature limit and the largest length budget of the campaigns, each with a
small tolerance for runs that stop on their iteration budget marginally outside their
bound. The condition applies to the achieved values, so coil sets from campaigns with
different curvature limits and length budgets enter the same pool.

Equation~\eqref{eq:joint} is the joint distribution from which the figures and tables
of this paper are built, not the only one the dataset supports. We release the
Cartesian coordinates of every coil together with the Fourier coefficients of the
coils and of the boundaries. A reader can therefore form a different joint
distribution, over raw coordinates, over harmonic content or over any other quantity
derived from the geometry of a boundary or of a coil set, and ask the same questions
of it. The three operations and the box probability apply to any such joint
distribution.

The following sections apply these operations to \eqref{eq:joint}.
Section~\ref{sec:results} marginalises the requirement $\mathbf r$ over the campaigns
and splits by $\nfp$ and $n_c$ where it says so. Its two measures, defined in the next
subsection, are differences of \eqref{eq:box} between parts of the dataset.
Section~\ref{sec:oracle} conditions on $n_c$, the length budget and the curvature
limit and marginalises the requested clearances. Every quantity reported is a
probability or a difference of probabilities, in probability points. The unit is the
same whichever question is asked and whichever variables are conditioned on, so
numbers from different figures and tables compare directly, and it is the unit in
which a requirement is stated.

\subsection{Relevance and redundancy}
Conditioning \eqref{eq:box} on a single predictor $X_j$ and integrating the others
$X_{-j}$ out gives
\begin{equation}
  P\big(\mathbf c \;\big|\; X_j\!=\!x_j\big)\;=\;\int
    P\big(\text{box}(\mathbf c)\;\big|\;X_j\!=\!x_j,\;X_{-j}\!=\!x_{-j}\big)\,
    p\big(x_{-j}\;\big|\;x_j\big)\,\mathrm{d}x_{-j},
  \label{eq:onepred}
\end{equation}
where $\text{box}(\mathbf c)$ denotes the event in \eqref{eq:box}. The conditional
density $p(x_{-j}\mid x_j)$ makes this an \emph{observational} statement. The other
quantities are integrated out with the correlations to $X_j$ that the dataset has, so
the shift measured along $X_j$ includes the shifts of every quantity correlated with
it. The redundancy analysis below separates the part of that shift that belongs to
$X_j$ alone. A single value $x_j$ belongs to one equilibrium, so \eqref{eq:onepred} is
estimated on bands of $X_j$ rather than at points.

We define the \emph{relevance} of a predictor $X=X_j$ as the shift $\Delta P$ in the
probability of the box when $X$ moves from the lowest fraction $\alpha$ of its
distribution to the highest. With $p$ the density of $X$, $x_q=F_X^{-1}(q)$ its
$q$-quantile and $\alpha$ the mass of each tail,
\begin{equation}
  \Delta P(X)=\frac{1}{\alpha}\left[\int_{x_{1-\alpha}}^{\infty}
      P(\mathbf c\mid X_j\!=\!x)\,p(x)\,\mathrm{d}x
    \;-\;\int_{-\infty}^{x_{\alpha}}
      P(\mathbf c\mid X_j\!=\!x)\,p(x)\,\mathrm{d}x\right],
  \label{eq:deltaP-int}
\end{equation}
in probability points. Each integral is the conditional expectation of
\eqref{eq:onepred} over one tail, so $\Delta P$ is a difference between two
populations. The difference is well defined whatever $P(\mathbf c\mid X_j\!=\!x)$
does between the two tails, and no assumption on the shape of that function is
needed. As a design statement, $\Delta P$ is the change in the probability that an
equilibrium admits a coil set meeting the requirement when the equilibrium is moved
from the lowest fraction $\alpha$ of $X$ to the highest. $\Delta P$ is estimated on
equal-count quantile bins of $X$, as set out in Appendix~\ref{app:estimation}. The
same difference taken between neighbouring bins gives the change in probability per
step along $X$, which answers where along a predictor a change pays.

The \emph{redundancy} of a predictor $X$ against another predictor $Z$ is the same
shift measured at fixed $Z$, where $Z$ may be discrete, such as $\nfp$ or $n_c$. With
the quantiles of $X$ taken within the slice $Z=z$, $x_q(z)=F^{-1}_{X\mid Z=z}(q)$,
\begin{equation}
  \Delta P(X\mid z)=\frac{1}{\alpha}\left[\int_{x_{1-\alpha}(z)}^{\infty}
      P(\mathbf c\mid X_j\!=\!x,\,Z\!=\!z)\,p(x\mid z)\,\mathrm{d}x
    \;-\;\int_{-\infty}^{x_{\alpha}(z)}
      P(\mathbf c\mid X_j\!=\!x,\,Z\!=\!z)\,p(x\mid z)\,\mathrm{d}x\right],
  \label{eq:deltaP-cond}
\end{equation}
which is \eqref{eq:deltaP-int} with $p(x)$ replaced by $p(x\mid z)$.
Equation~\eqref{eq:deltaP-int} is the change in probability produced by learning the
value of $X$ when nothing else is known. Equation~\eqref{eq:deltaP-cond} is the change
produced by learning $X$ when $Z$ is already known. If $X$ carries no information
about feasibility beyond what $Z$ supplies, \eqref{eq:deltaP-cond} is zero. If none of
the information of $X$ is supplied by $Z$, \eqref{eq:deltaP-cond} equals
\eqref{eq:deltaP-int}. Redundancy is the comparison of the two. The quantity reported
in Section~\ref{sec:redundancy} is
\begin{equation}
  U(X)\;=\;\min_{Z\in\mathcal{Z},\,Z\neq X}\;
    \frac{\operatorname*{med}_{z\sim p(z)}\big[\Delta P(X\mid z)\big]}
         {\Delta P(X)},
  \label{eq:unique}
\end{equation}
the \emph{unique share} of $X$, the fraction of its shift that $X$ retains once the
single other predictor that overlaps it most is known. The median in \eqref{eq:unique}
is taken over the distribution of $Z$. It is a median rather than a mean so that a
single thin band of $Z$ cannot dominate it. The set $\mathcal{Z}$ of conditioning
predictors is fixed and may contain $X$ itself, hence the condition $Z\neq X$, since
$\Delta P(X\mid X)$ is zero by construction. $U$ is not symmetric in $X$ and $Z$. The
differenced quantity is always the shift of $X$, and $Z$ only selects the subset in
which that shift is measured. As a ratio of two shifts, neither the retained fraction
for a given $Z$ nor its minimum $U$ is confined to $[0,1]$. Values above one and below
zero occur and are discussed in Section~\ref{sec:redundancy}, which also states which
quantities form $\mathcal{Z}$. Appendix~\ref{app:estimation} gives the estimate of
\eqref{eq:unique}.

Neither measure is new in kind. $\Delta P$ is a risk difference between extreme
exposure quantiles, the contrast that epidemiology reports for a continuous exposure,
usually as a relative risk rather than a difference \cite{bennette2012}. Its
model-based counterpart is the range of a partial dependence function, with which
\cite{greenwell2018} measure variable importance. $U$ is a redundancy analysis in the
sense of \cite{yu2004}, who separate relevance from redundancy and call a feature
redundant when another feature forms an approximate Markov blanket for it. Our minimum
over $Z$ asks that question with the retained shift in place of their symmetric
uncertainty. The information-theoretic analogues are conditional mutual information
and the unique information of partial information decomposition \cite{williams2010}.
We do not use them, for two reasons. First, probability points are the unit in which
a requirement is written, and bits are not. Second, the mutual information between a
predictor and a binary outcome is bounded by the entropy of the outcome, and that
entropy falls to zero as the probability of the outcome does. A demanding
requirement, met by few configurations, would make every predictor look
uninformative, and the measure would not compare across requirement levels. A fully
Bayesian alternative, projection predictive selection \cite{piironen2020}, asks how
small a subset of predictors predicts as well as a reference model and handles
correlated predictors by construction. We use the counted version because it needs no
reference model and no assumption on the shape of $P(\text{box}\mid X)$.

\section{Results}\label{sec:results}
The predictors of this section are properties of the stage-one equilibrium alone,
computed without any coil and penalisable in a stage-one objective function. A
predictor with a large shift is therefore a quantity that a stage-one optimisation can
act on to make an equilibrium easier to coil, and the redundancy analysis of
Section~\ref{sec:redundancy} says which predictors carry information of their own.

\subsection{How the two clearance requirements combine}\label{sec:attainable}
\begin{figure}[t]
\centering
\includegraphics[width=\textwidth]{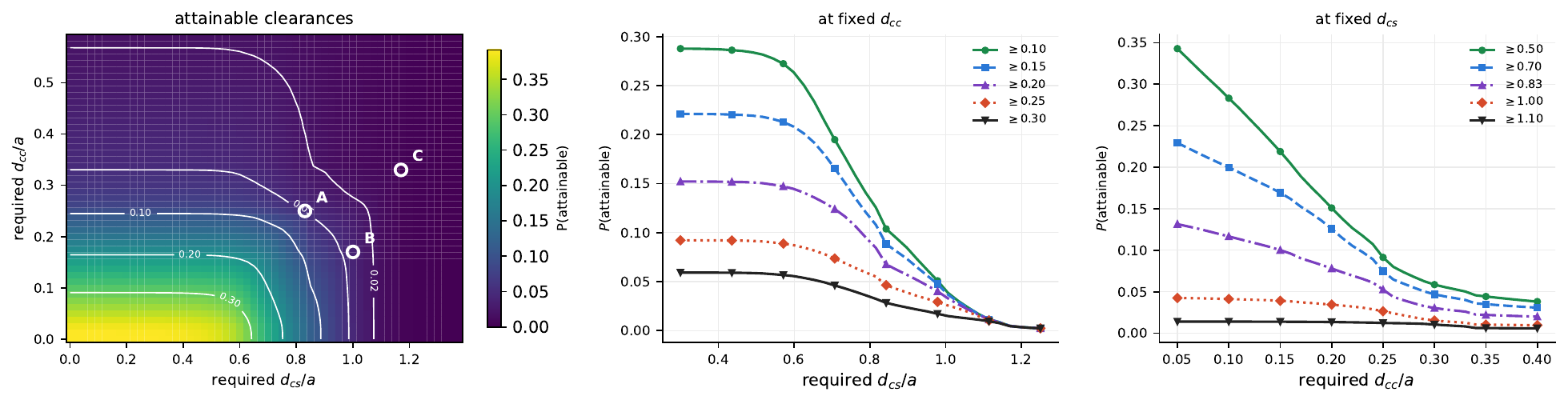}
\caption{Probability that a configuration admits a coil set reaching at least the
indicated clearances, with $\langle|\mathbf B\cdot\mathbf n|/|\mathbf B|\rangle\le
5\times10^{-3}$, among coil sets built at $\kappa a\le\KappaCut$ and
$L_{\rm norm}\le\LnormCut$. Every predictor is marginalised, as in
\eqref{eq:marginal}. Only one of the two requirements limits attainment at a time.
\emph{Left}: the iso-probability contours turn a corner instead of running diagonally;
circles mark the three constraint sets of Table~\ref{tab:families}. \emph{Centre and
right}: the same surface read along one axis. Each curve is flat while the
\emph{other} requirement is the limit, so tightening this one costs nothing there, and
the curves merge once it takes over, after which the other no longer matters. A
trade-off between the two would show neither the flat stretches nor the merging.}
\label{fig:plane}
\end{figure}

Figure~\ref{fig:plane} marginalises every predictor and shows the probability that a
configuration admits a coil set meeting a given pair of clearances,
\begin{equation}
  P(\mathbf c)\;=\;\int P\big(\text{box}(\mathbf c)\;\big|\;X\!=\!x\big)\,p(x)\,\mathrm{d}x,
  \label{eq:marginal}
\end{equation}
where $\text{box}(\mathbf c)$ is the event of \eqref{eq:box} and $p(x)$ is the
distribution of the equilibria. Equation~\eqref{eq:marginal} is \eqref{eq:box} with
the conditioning integrated out, so it is the probability of the box over the whole
population, before any geometry is known. The figure plots it over the two clearance
thresholds $c_1$ and $c_2$ at the field-error threshold $c_3$ of
Section~\ref{sec:achieved}. In the estimate, $p(x)$ is the empirical distribution over
the configurations, each with equal mass, and not over the coil sets. A configuration
on which many coil sets were optimised is still one draw from $p(x)$.

The figure shows that the two clearances limit attainment separately. At a given
coil--coil requirement the probability does not depend on the coil--surface clearance
demanded alongside it, until the coil--surface clearance becomes the stricter of the
two and then sets the probability alone. Neither clearance can be traded for the
other. Moving the coils outward, adding coils or starting from a milder equilibrium
improves both clearances at once, so giving up one does not buy the other. The two
clearances are not statistically independent either. Under independence both would
limit attainment at every requirement, whereas here only one does at a time, and the
achieved clearances are positively dependent.

The three constraint sets are marked in the figure. Sets A and B have similar
probabilities and are comparable specifications reached by different routes. Set C is
far harder in both clearances at once, so it is a qualitatively different requirement
and not a slightly harder one.

\subsection{Geometry of feasible configurations}
\begin{figure}[p]
\centering
\includegraphics[width=\textwidth]{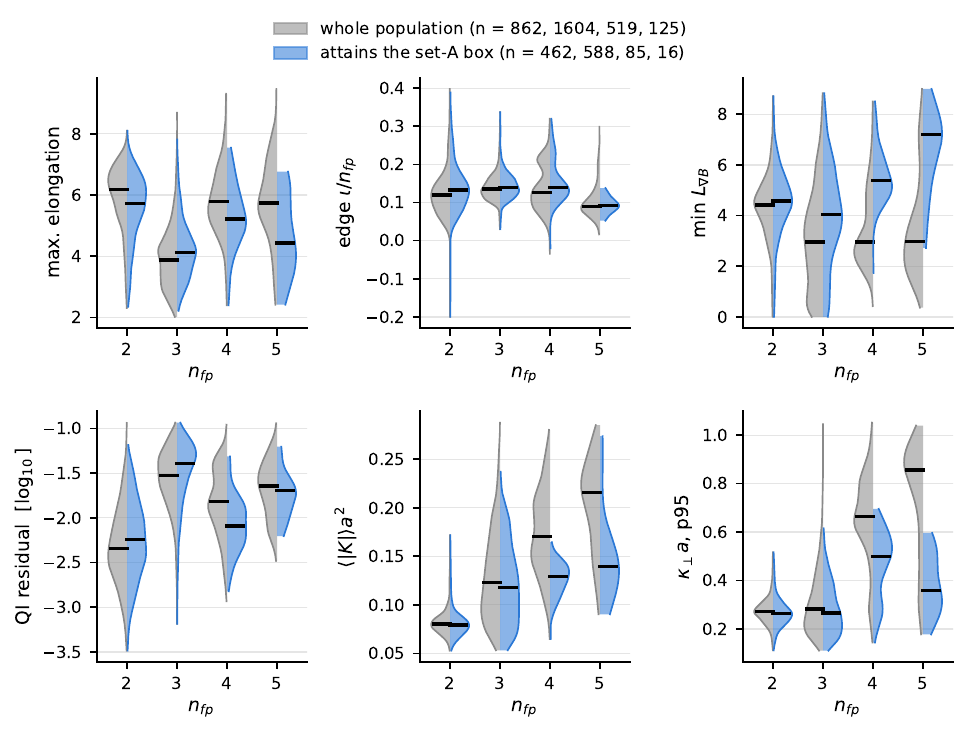}
\caption{Stage-one scalars and surface curvature versus $\nfp$ for the optimised
boundaries: maximum elongation, edge rotational transform per field period, minimum
normalised magnetic-gradient scale length, QI residual, area-weighted Gaussian curvature
$\langle|K|\rangle a^2$ and the p95 of the transverse bending $\kappa_\perp a$. Each
violin is split: left half the whole population (grey), right half the configurations
admitting a coil set inside the set-A box (blue); horizontal ticks mark the medians.}
\label{fig:plasma}
\end{figure}

Conditioning \eqref{eq:joint} on the coil requirement instead of on the geometry gives
the distribution of the equilibrium quantities among the configurations that meet the
requirement,
\begin{equation}
  p\big(X_1,\dots,X_p \;\big|\; d_{cs}/a\ge c_1,\; d_{cc}/a\ge c_2,\;
       \langle|\mathbf B\cdot\mathbf n|/|\mathbf B|\rangle\le c_3\big),
  \label{eq:xgivenbox}
\end{equation}
Compared with the unconditioned distribution, \eqref{eq:xgivenbox} shows which
quantities differ between the feasible configurations and the rest. A quantity with
the same distribution in both groups says nothing about feasibility on its own.
Figure~\ref{fig:plasma} makes this comparison at the set-A box, for four stage-one
scalars and two surface curvatures.

These quantities were chosen to describe the population, not to predict attainment.
Which quantities predict attainment is the question of Section~\ref{sec:relevance},
and the leaders of that ranking, the peak principal curvature and the peak geodesic
torsion, are not drawn here.

Equilibria that admit a feasible coil set tend to have a larger minimum
magnetic-gradient scale length, lower surface curvature and transverse bending and
lower elongation, while their edge rotational transform and QI residual barely differ
from the rest. The differences are small at $\nfp=2$ and 3 and
large at $\nfp=4$ and 5. The feasible groups at $\nfp=4$ and 5 hold a few dozen and
about a dozen configurations, so they support the direction of the differences but
not their size.

\subsection{Which boundary features matter}\label{sec:relevance}
\begin{figure}[tp]
\centering
\includegraphics[width=\textwidth]{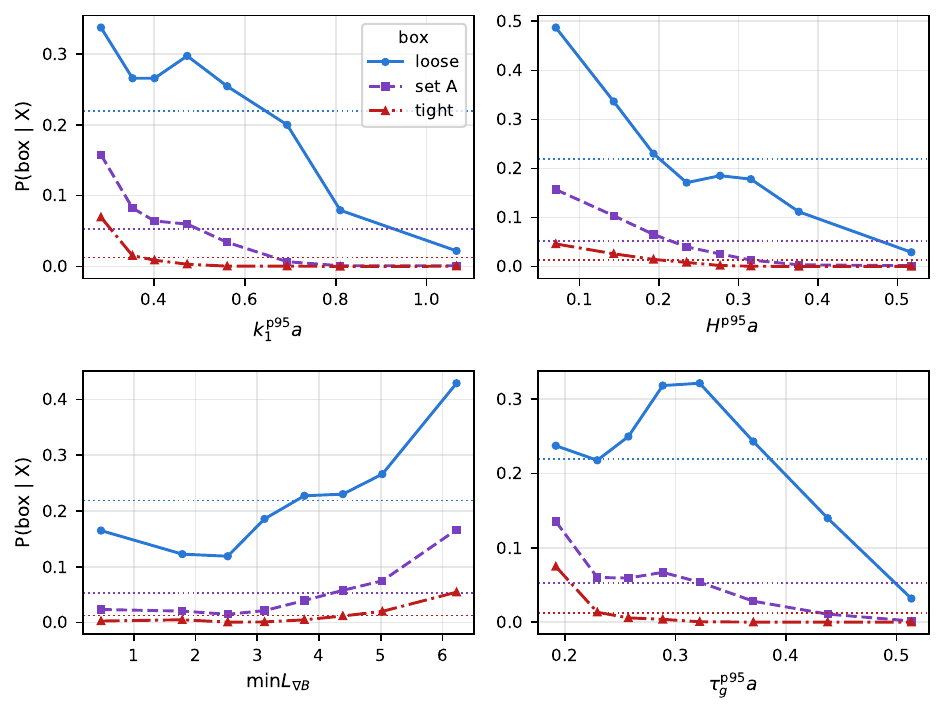}
\caption{Probability of meeting the box for the four leading predictors of
Table~\ref{tab:deltap}, conditioned on one predictor at a time with all others
marginalised, for three choices of the required clearances. The loose box
is $d_{cs}/a\ge0.50$, $d_{cc}/a\ge0.15$, the set-A box $0.83$, $0.25$ and the tight
box $1.00$, $0.33$, all at $\langle|\mathbf B\cdot\mathbf n|/|\mathbf B|\rangle\le
5\times10^{-3}$. Dotted lines are the unconditional probability, so the vertical
distance from them is the shift in probability points.}
\label{fig:curves}
\end{figure}

Figure~\ref{fig:curves} shows \eqref{eq:onepred} for one predictor at a time at three
requirement levels, a loose box, the set-A box and a tight box, and
Table~\ref{tab:deltap} lists the shift $\Delta P$ of \eqref{eq:deltaP-int} at the
set-A box, estimated as in Appendix~\ref{app:estimation}.

The shifts are large. A configuration in the lowest eighth of the peak mean curvature
meets the set-A specification far more often than one in the highest eighth, which
almost never does. Three groups of predictors emerge. The surface curvature measures,
the peak principal curvature $k_1^{\rm p95}$, the peak mean curvature $H^{\rm p95}$,
the mean principal curvature $\langle k_1\rangle$ and the Gaussian curvature
$\langle|K|\rangle$, give the largest shifts, all negative. Sharper boundaries admit
less clearance. Four field-line quantities behave in the same way and are interleaved
with them. The peak geodesic torsion is among the leaders at every requirement level,
and the mean geodesic torsion, the peak field-line curvature and the peak normal
curvature follow. The two directional measures of Section~\ref{sec:features}, the peak
cross-section curvature $\kappa_\theta^{\rm p95}$ and the peak transverse bending
$\kappa_\perp^{\rm p95}$, rank well below $k_1^{\rm p95}$. Each is the normal
curvature along a single tangent direction and records only the indentations aligned
with that direction, whereas the peak principal curvature is the maximum normal
curvature over all directions and records the deepest indentation whatever its
orientation. The direction-independent quantity outranks both of its directional
components. The minimum magnetic-gradient scale length $\min L_{\nabla B}$ is the one
leading predictor with a positive shift, of the same size as the leading curvature
shifts.

Table~\ref{tab:deltap} also lists the unique share of each predictor, defined in
\eqref{eq:unique} and discussed in Section~\ref{sec:redundancy}. Every predictor in
the table keeps its direction at all four periodicities
(Section~\ref{sec:interaction}), so none is an artefact of the mixture of
periodicities.

\begin{table}[t]
\centering
\caption{Shift in attainment probability from the lowest to the highest band of each
predictor at the set-A box, $d_{cs}/a\ge0.83$ and $d_{cc}/a\ge0.25$.
``Unique share'' is the smallest value, over the conditioners $Z$ of
Section~\ref{sec:redundancy}, of the fraction of $\Delta P$ that survives inside bands
of $Z$: how much of the shift is still there when
the single most overlapping other predictor is held fixed, so a high value means $X$
cannot be replaced by any one of the others. It is computed for the \NCondRows\ leading
predictors, the rows of Figure~\ref{fig:conditional}.}
\label{tab:deltap}
\small
\begin{tabular}{l r c}
\toprule
predictor & $\Delta P$ & unique share \\
\midrule
$k_1^{\rm p95}a$ & -0.157 & 59\% \\
$H^{\rm p95}a$ & -0.155 & 32\% \\
$\min L_{\nabla B}$ & +0.143 & 39\% \\
$\tau_g^{\rm p95}a$ & -0.134 & 20\% \\
$\langle k_1\rangle a$ & -0.117 & -4\% \\
$\kappa_n^{\rm p95}a$ & -0.095 & -10\% \\
$\kappa_B^{\rm p95}a$ & -0.095 & -8\% \\
$\langle|K|\rangle a^2$ & -0.094 & -25\% \\
$\kappa_\perp^{\rm p95}a$ & -0.089 & --- \\
$K^{\rm p95}a^2$ & -0.086 & --- \\
\bottomrule
\end{tabular}

\end{table}

\subsection{Redundancy among the features}\label{sec:redundancy}
Many of these quantities are different descriptions of the same geometry, so a large
shift does not by itself mean independent information. The first indication is their
correlation. Table~\ref{tab:rho} gives the Spearman correlation between the three
leading predictors on the whole population, with ranks taken within each $\nfp$, which
stratifies the correlation by periodicity. The two surface curvature measures are
strongly correlated, and both are anti-correlated with $\min L_{\nabla B}$.

Correlation is an indication of redundancy, not a measure of it. Two quantities that
vary together share part of their variation, but nothing guarantees that the shared
part is the part that predicts feasibility. The quantity needed is the shift a
predictor still produces once the other is known, which is the unique share
\eqref{eq:unique}. By the unique share column of Table~\ref{tab:deltap}, three predictors keep at least a
third of their shift once the single most overlapping other quantity is held fixed.
These are $k_1^{\rm p95}$, $\min L_{\nabla B}$ and $H^{\rm p95}$, and $k_1^{\rm p95}$
keeps the most. Every other predictor is mostly a restatement of a quantity already in
the table. The few
negative entries mark quantities whose shift comes entirely from the overlapping
predictor.

\begin{figure}[tp]
\centering
\includegraphics[width=\textwidth]{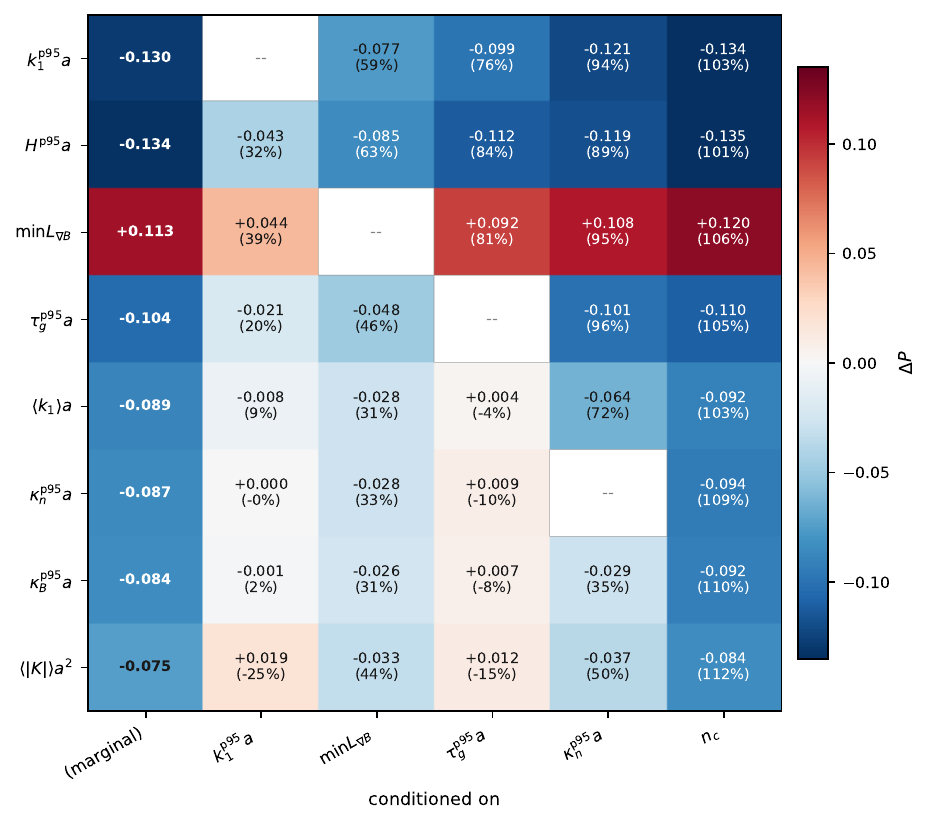}
\caption{$\Delta P$ recomputed inside bands of a second variable. Rows are the
predictors $X$, columns the conditioners $Z$. The leftmost column, marked marginal, is
$\Delta P(X)$ of \eqref{eq:deltaP-int}; each other cell gives the median shift within
bands of the column variable, the numerator of \eqref{eq:unique}, and, in brackets,
its ratio to the marginal shift. The unique share of Table~\ref{tab:deltap} is the
smallest bracketed value along a row, so this figure is that column unsummarised.
Conditioners that leave every shift nearly intact ($\nfp$, the axis waviness, the
concavity depth, the edge mirror ratio and the average triangularity) are omitted.}
\label{fig:conditional}
\end{figure}

Figure~\ref{fig:conditional} shows the conditioning behind that column, with the shift
of each leading predictor recomputed inside bands of each conditioner $Z$ of
\eqref{eq:unique}. The conditioners are chosen by walking the predictors in order of
decreasing $|\Delta P|$ and keeping a quantity when its shift is large compared with
the unconditional probability of the box and its rank correlation with every quantity
already kept is low, with the thresholds given in Appendix~\ref{app:estimation}. This
leaves \CondList, together with the two design variables $\nfp$ and $n_c$. The peak
principal curvature retains more than half of its shift against every conditioner and
is the only predictor that does. The scale length $\min L_{\nabla B}$, the peak
mean curvature and the peak geodesic torsion follow, all limited by $k_1^{\rm p95}$
itself. The remaining predictors lose their whole shift once the peak geodesic torsion
or $k_1^{\rm p95}$ is held fixed, so their apparent effect on attainment is that of the
quantity they vary with.

A retained fraction above one occurs when the conditioner acts on attainment in the
direction opposite to the predictor, so that marginalising over the conditioner had
cancelled part of the predictor's shift. Half of these cases condition on the coil
count, the one quantity in the figure set by the campaign rather than by the
equilibrium, which raises attainment and co-varies with the geometry the campaigns
were run on. A negative fraction means that the shift changes sign once the
conditioner is fixed. The Gaussian curvature lowers attainment marginally but not
within bands of the peak geodesic torsion, so its marginal shift is mostly inherited
from its correlation with the torsion, and once $\tau_g^{\rm p95}$ is known the
Gaussian curvature adds little.

\begin{table}[ht]
\centering
\caption{Spearman correlation between the leading predictors on the whole
population, with ranks taken within each $\nfp$ so that offsets between
periodicities do not pose as correlation. These three are the predictors that reach
the top ten of 44 at all three requirement levels.}
\label{tab:rho}
\small
\begin{tabular}{lrrr}
\toprule
 & $k_1^{\rm p95}a$ & $H^{\rm p95}a$ & $\min L_{\nabla B}$ \\
\midrule
$k_1^{\rm p95}a$ & $1$ &  &  \\
$H^{\rm p95}a$ & $+0.82$ & $1$ &  \\
$\min L_{\nabla B}$ & $-0.59$ & $-0.42$ & $1$ \\
\bottomrule
\end{tabular}

\end{table}

\subsection{How feasibility depends on each coil requirement}\label{sec:tradeoff}
\begin{figure}[tp]
\centering
\includegraphics[width=\textwidth]{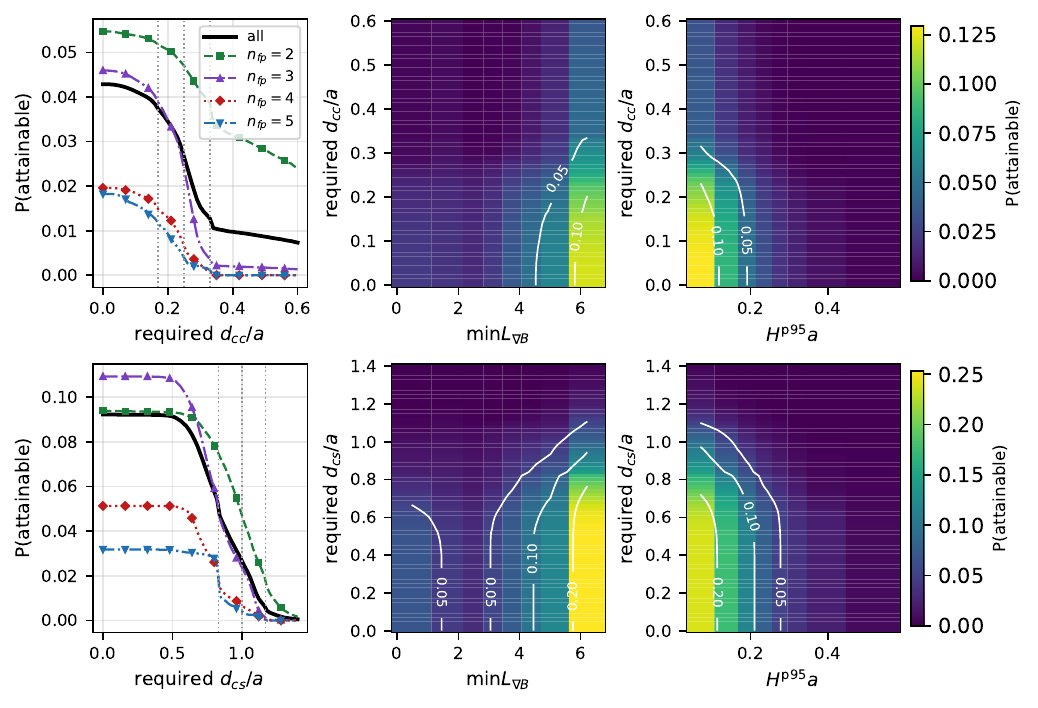}
\caption{Sweeping one clearance requirement with the other held fixed: the coil--coil
clearance at $d_{cs}/a\ge1.0$ (top row) and the coil--surface clearance at
$d_{cc}/a\ge0.25$ (bottom row). Left: the marginal curve, overall and per periodicity;
dotted verticals mark the three constraint sets. Centre and right: the same probability
conditioned on $\min L_{\nabla B}$ and on $H^{\rm p95}$, with iso-probability contours
in white. Following one contour gives the trade-off between boundary geometry and the
achievable specification.}
\label{fig:tradeoff}
\end{figure}

Here we look at the probability of attaining a coil--coil or a coil--surface
clearance while the other clearance is held fixed at a value of the campaign grid.
With $\mathbf c=(c_1,c_2,c_3)$ the thresholds of \eqref{eq:box} and $c_3$ fixed
throughout, the marginal curve of each clearance is \eqref{eq:marginal} along one
line of the plane in Figure~\ref{fig:plane},
\begin{equation}
  S_{cc}(c)\;=\;P\big(\mathbf c=(1.0,\,c,\,c_3)\big),\qquad
  S_{cs}(c)\;=\;P\big(\mathbf c=(c,\,0.25,\,c_3)\big),
  \label{eq:sweep}
\end{equation}
and the conditioned version is \eqref{eq:onepred} at the same thresholds.
Figure~\ref{fig:tradeoff} shows $S_{cc}$ and $S_{cs}$, each marginal and conditioned on
$\min L_{\nabla B}$ and $H^{\rm p95}$.

Across the thresholds of the campaign grid the probability falls by a large factor
for either clearance, and more steeply for the coil--surface clearance. Split by
periodicity, $\nfp=2$ is the most accommodating at every threshold of either
clearance, and its lead grows as the requirement tightens. The predictors matter more
at loose requirements than at tight ones, where attainment goes to zero whatever the
equilibrium.

Conditioned on one predictor at a time, the figure confirms that a larger
$\min L_{\nabla B}$ raises the coil--surface clearance attainable at a given
probability, so the stage-one field can be reproduced by coils farther from the
surface. It raises the coil--coil clearance in the same measure, however. Requiring
one clearance alone, with the other unconstrained, $\min L_{\nabla B}$ ranks among the
leading predictors of attainment for both clearances, behind $H^{\rm p95}$ throughout
and behind $k_1^{\rm p95}$ at most levels. The two clearances are governed by the same
quantities in nearly the same order.

\paragraph{The curvature limit.} In the constraint sets of Table~\ref{tab:families}
the curvature limit and the clearances change together. The curvature sweep varies the
curvature limit alone, at the set-A clearances and fixed $n_c$ and ltr, on the same
configurations at every level. Table~\ref{tab:ksweep} gives the result. Relaxing the
limit over the swept range leaves the probability of the set-A box nearly unchanged,
and improves the field error and the achieved coil--coil clearance
only marginally, whereas the coil count and the length headroom change the same
probability by about an order of magnitude. The limit is active at every level. The
coils take all the curvature they are allowed, so the curvature is needed to reproduce
the field, but the additional allowance does not convert into clearance. Within
$2.5\le k_{\max}a\le4$ the curvature limit therefore does not change which equilibria
can be coiled at the set-A clearances. The few coil sets that stay below the limit
belong mostly to $\nfp=2$ equilibria, whose coils need little curvature.

\begin{table}[ht]
\centering
\caption{The curvature sweep: the set-A clearances at $k_{\max}a=2.5$, $3$, $3.5$ and $4$, for
each coil count and length headroom. Fractions of configurations whose coil set lies
inside the set-A box, and whose field error is at most $5\times10^{-3}$, over the
configurations run at every level of the group. At ltr $0.6$ the $k_{\max}a=3$ campaigns cover
$\nfp=4,5$ only and are not shown.}
\label{tab:ksweep}
\small
\begin{tabular}{c c r c c c c c c c c}
\toprule
 & & & \multicolumn{4}{c}{inside the set-A box} & \multicolumn{4}{c}{field error $\le5\times10^{-3}$} \\
$n_c$ & ltr & configs & $2.5$ & $3$ & $3.5$ & $4$ & $2.5$ & $3$ & $3.5$ & $4$ \\
\midrule
5 & 0.9 & 2976 & 0.020 & 0.021 & 0.022 & 0.022 & 0.423 & 0.432 & 0.439 & 0.443 \\
6 & 0.9 & 2951 & 0.045 & 0.046 & 0.049 & 0.050 & 0.575 & 0.589 & 0.596 & 0.594 \\
5 & 0.6 & 2918 & 0.005 & --- & 0.005 & 0.005 & 0.198 & --- & 0.209 & 0.208 \\
6 & 0.6 & 2939 & 0.012 & --- & 0.015 & 0.015 & 0.333 & --- & 0.344 & 0.346 \\
\bottomrule
\end{tabular}

\end{table}

\subsection{Behaviour within each periodicity}\label{sec:interaction}
\begin{figure}[tp]
\centering
\includegraphics[width=\textwidth]{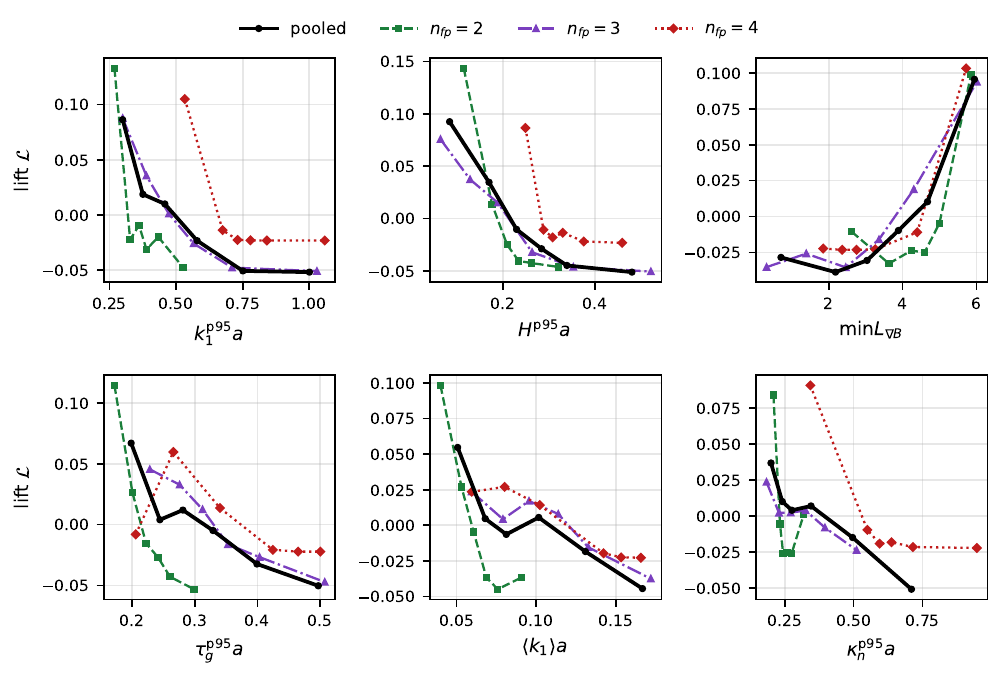}
\caption{Lift over the unconditional probability of each periodicity, \eqref{eq:lift},
for the set-A box. A predictor that is a design rule shows the
same sign and shape in every $\nfp$; one that reflects the composition of the
population does not. The pooled curve is black. $\nfp=5$ is absent because no band
reaches the minimum of 25 configurations.}
\label{fig:bynfp}
\end{figure}

Attainment falls with periodicity and rises with the number of coils per half period.
Table~\ref{tab:choice} in Section~\ref{sec:guidance} gives the two dependences
together. Here we look at the behaviour of the equilibrium quantities within each
periodicity. Because the unconditional probability differs strongly between
periodicities, Figure~\ref{fig:bynfp} does not compare $P(\text{box}\mid X,\nfp)$
itself but its deviation from the unconditional probability of the same periodicity,
which we call the lift,
\begin{equation}
  \begin{split}
  \mathcal{L}(x\mid\nfp)&=P(\text{box}\mid X\!=\!x,\nfp)-
    \int P(\text{box}\mid X\!=\!x',\nfp)\,p(x'\mid\nfp)\,\mathrm{d}x'\\
  &=P(\text{box}\mid X\!=\!x,\nfp)-P(\text{box}\mid\nfp).
  \end{split}
  \label{eq:lift}
\end{equation}
The subtracted term is \eqref{eq:marginal} taken within one periodicity, the
probability before $X$ is known, so the lift is the change that learning $X=x$ makes
to it. All curves are then measured from the same zero and only their sign and shape
are compared.

Four of the six leading predictors, $k_1^{\rm p95}$, $H^{\rm p95}$, $\langle
k_1\rangle$ and $\kappa_n^{\rm p95}$, lower attainment at every periodicity, and
$\min L_{\nabla B}$ raises it at every periodicity. The geodesic torsion is the
exception. At $\nfp=4$ its lift is not monotonic, so the non-monotonic pooled
dependence in Figure~\ref{fig:curves} comes from the mixture of periodicities rather
than from $\tau_g$ itself. Every predictor of Table~\ref{tab:deltap} keeps its
direction at every $\nfp$.

\section{A proxy model of attainment}\label{sec:oracle}
The aim of this section is a differentiable probabilistic proxy for coil feasibility
that can be used in stage one, where no coil set exists yet. Section~\ref{sec:results}
estimated the box probability \eqref{eq:box} as a function of one or two predictors at
a time, with the other predictors and the requirement $\mathbf r$ integrated out. The
estimate was a count over quantile bins, a histogram. A designer asks for the same
probability conditioned on all $p$ predictors and on the requirement at once. There
the histogram fails, because no bin of the $p$-dimensional predictor space holds more
than one configuration. The probability has to be modelled as a smooth parametric
function of its arguments, fitted to the whole dataset, which interpolates between the
configurations and extends to an equilibrium outside them. The model reproduces the
marginal and the conditional probabilities of Section~\ref{sec:results}, so an
independent estimator confirms the counted results, and its Bayesian estimate of the
effective number of parameters confirms the redundancy of Section~\ref{sec:redundancy},
in that the data determine only about half of the coefficients. The quantity modelled
is \eqref{eq:box} with its thresholds and the coil design as inputs,
\begin{equation}
  P\big(d_{cs}/a\ge c_1,\;d_{cc}/a\ge c_2,\;
       \langle|\mathbf B\cdot\mathbf n|/|\mathbf B|\rangle\le t_b
       \;\big|\;X_1=x_1,\dots,X_p=x_p,\,\nfp,\,n_c,\,L_{\rm target},\,k_{\max}\big),
  \label{eq:full}
\end{equation}
the probability that a coil set built on this equilibrium with $n_c$ coils per half
period, length budget $L_{\rm target}$ and curvature limit $k_{\max}$ achieves the
clearances $c_1$ and $c_2$ and the field-error tolerance $t_b$. This probability is a
property of the dataset and not of the equilibrium alone. It is the rate at which the
stage-two optimisation of Section~\ref{sec:coilopt} reached the box, averaged over the
clearances the campaigns requested, with the same convention as every probability of
Section~\ref{sec:results}. In use the model starts from the Fourier coefficients of a
boundary. The quantities $X_j$ are computed from them (Appendix~\ref{app:geometry}),
the designer supplies the thresholds and the design, and the model returns the
probability. The end of this section gives its gradient with respect to the
coefficients.

\paragraph{The modelled distribution.} Given an equilibrium and a coil requirement, we
treat the achieved $C_1=d_{cs}/a$, $C_2=d_{cc}/a$ and field error $B$ as random
variables with joint density $f(c_1,c_2,b\mid\mathbf u)$. We model not $f$ but the
probability of the box \eqref{eq:box},
\begin{equation}
\begin{split}
  S(c_1,c_2,t_b\mid\mathbf u)&=P\big(C_1\ge c_1,\;C_2\ge c_2,\;B\le t_b\mid\mathbf u\big)\\
  &=\int_{c_1}^{\infty}\!\!\int_{c_2}^{\infty}\!\!\int_{0}^{t_b}
    f(x_1,x_2,b\mid\mathbf u)\,\mathrm{d}b\,\mathrm{d}x_2\,\mathrm{d}x_1,
\end{split}
  \label{eq:surv}
\end{equation}
which is \eqref{eq:full}, the integral of $f$ over the box, so that
$f=\partial^3S/\partial c_1\,\partial c_2\,\partial t_b$. The two carry the same
information, and $S$ is the one the designer asks for. The input vector $\mathbf u$
holds the $p$ equilibrium quantities, indicators of the periodicity,
and three design inputs, the coil count $n_c$, the length budget per coil
$L_{\rm target}/(2\pi a\,n_c)$ and the curvature limit $k_{\max}a$. All are
standardised to zero mean and unit variance. We model $S$ with the logistic function,
also called the sigmoid, of a weighted sum of the inputs,
\begin{equation}
  S=\sigma(\eta)=\frac{1}{1+e^{-\eta}},\qquad
  \eta=\beta_0+\boldsymbol\beta_u^{\top}\mathbf u
  +\boldsymbol\theta^{\top}\mathbf g(c_1,c_2,t_b),
  \label{eq:surv-logit}
\end{equation}
where $\eta=\log[S/(1-S)]$, the inverse of the logistic function, is the log-odds.
The vector $\mathbf g$ holds the threshold inputs: $c_1$, $c_2$, $\log_{10}t_b$, the
larger of the two standardised clearance thresholds, $\max(z_1,z_2)$, and
piecewise-linear terms $\max(0,c-q)$, the hinge functions of \cite{friedman1991},
with knots $q$ at fixed levels of each clearance
across its range, standardised like $\mathbf u$.

\begin{figure}[tp]
\centering
\includegraphics[width=\textwidth]{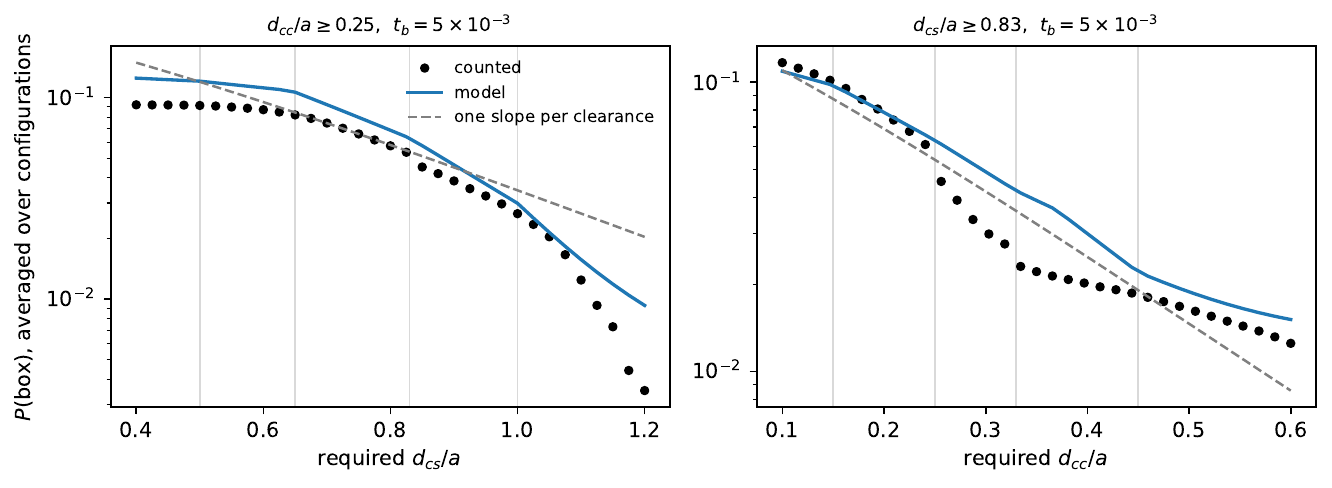}
\caption{The step the threshold terms describe. Probability of the box along one
required clearance, the other at its set-A value and $t_b=5\times10^{-3}$, averaged
over all configurations: the counted fraction (points), the model
\eqref{eq:surv-logit} (solid) and the same model with one slope per clearance in
place of the piecewise-linear and corner terms (dashed). Vertical lines mark the
knots $q$. On the logarithmic scale a single logistic slope is nearly a straight
line; the counted step is not.}
\label{fig:step}
\end{figure}

As a function of a required clearance, $S$ is a step that falls from near one to near
zero as the requirement grows. The term $\boldsymbol\beta_u^{\top}\mathbf u$ sets the
location of the step, the clearance at which $S=1/2$, so an equilibrium with larger
$\boldsymbol\beta_u^{\top}\mathbf u$ reaches larger clearances. The threshold
coefficients $\boldsymbol\theta$ set the shape of the step, the same for every
equilibrium. Read along one clearance with a single slope, \eqref{eq:surv-logit} says
that the achieved clearance follows a logistic distribution whose location depends
linearly on the inputs, the logistic model of binary response data
\cite{berkson1944,cox1958,mccullagh1989}. Letting the requirement enter as an input,
with coefficients shared across requirements, is the cumulative-link form of
\cite{mccullagh1980}, used in distribution regression \cite{foresi1995,chernozhukov2013}
to estimate a conditional distribution function by logistic regression. The
piecewise-linear terms let the step depart from the plain logistic shape. The data need this. The clearances the optimiser achieves spread broadly below
each requested value, so the counted probability does not follow one logistic curve
along a clearance. Figure~\ref{fig:step} shows that the piecewise-linear terms
reproduce the counted probability where a single logistic slope does not. The term
$\max(z_1,z_2)$ couples the two clearances, because only one of them limits attainment
at a time (Section~\ref{sec:attainable}). Every equilibrium therefore has the same
step, centred at a clearance that depends linearly on the equilibrium and the design.

\paragraph{Training units: boxes and labels.} The quantity to estimate, $S$, is a
probability over boxes, and the dataset contains no boxes. What it records for a coil
set is the achieved triple $(C_1,C_2,B)$, one draw from the distribution $f$ of
stage-two outcomes for that equilibrium, and $S(c_1,c_2,t_b\mid\mathbf u)$ is the
probability that such a draw lands inside the box. A training unit therefore needs two
things the record does not have, a box and a label, and both are constructed from the
triple. Every coil set enters several times, each time paired with a box drawn at
random over a range that covers the campaign grid (Appendix~\ref{app:estimation}). The
label of unit $i$ is whether its triple lies inside that box, $y_i=1$, or not,
$y_i=0$. Each label is one Bernoulli trial whose success probability is the model's
$S$ at the unit's own inputs and box,
\begin{equation}
  p(y_i\mid\boldsymbol\beta)=P_i^{\,y_i}(1-P_i)^{1-y_i},\qquad
  P_i=S(c_{1i},c_{2i},t_{bi}\mid\mathbf u_i)=\sigma(\mathbf x_i^{\top}\boldsymbol\beta),
  \label{eq:oracle}
\end{equation}
where $\mathbf x_i=(1,\mathbf u_i,\mathbf g_i)$ collects the inputs of unit $i$ and
$\boldsymbol\beta=(\beta_0,\boldsymbol\beta_u,\boldsymbol\theta)$ the coefficients of
\eqref{eq:surv-logit}, so that $\eta_i=\mathbf x_i^{\top}\boldsymbol\beta$ is the
log-odds of unit $i$. The coefficients are the unknowns of the fit, one per input and
per threshold input together with the constant. Fitting them to the labels is a
logistic regression \cite{mccullagh1989}. Each unit enters with a weight of one over
the number of coil sets of its configuration, divided by the number of boxes, so that
every configuration carries unit mass.

\paragraph{Objective function.} The unknowns other than the constant have a Gaussian
prior, $\beta_j\sim\mathcal{N}(0,\tau^2)$. The single scale $\tau$ is estimated from
the data by maximising the evidence, the marginal likelihood of the data with the
coefficients integrated out, as described below. With this prior the logarithm of the
posterior is the weighted log-likelihood of \eqref{eq:oracle} less a quadratic penalty,
\begin{equation}
  \mathcal{L}(\boldsymbol{\beta})=\sum_i w_i\big[y_i\eta_i-\log(1+e^{\eta_i})\big]
  -\frac{1}{2\tau^{2}}\lVert\boldsymbol{\beta}_{\rm pen}\rVert^{2},
  \label{eq:oracle-cost}
\end{equation}
with $w_i$ the weight of unit $i$ and $\boldsymbol\beta_{\rm pen}$ all coefficients but
the constant. The log-likelihood of a logistic regression is concave in
$\boldsymbol\beta$ and the penalty is strictly concave, so $\mathcal L$ has a unique
maximiser $\hat{\boldsymbol\beta}$. Its gradient and Hessian are those of logistic
regression with a quadratic penalty \cite{mccullagh1989,bishop2006}, and Newton
iteration finds $\hat{\boldsymbol\beta}$ in a few steps. The full fit, the mode, the
covariance of \eqref{eq:laplace} and the prior scale of \eqref{eq:evidence} together,
takes about a minute on a workstation.

\paragraph{Posterior of the coefficients.} The Laplace approximation
\cite{mackay1992class,bishop2006} replaces $\mathcal L$ by its second-order Taylor expansion about the
maximiser $\hat{\boldsymbol\beta}$. The exponential of a quadratic is a Gaussian, so
the posterior of the coefficients becomes Gaussian, centred at $\hat{\boldsymbol\beta}$
and with the negative Hessian of $\mathcal L$ as its inverse covariance,
\begin{equation}
  \boldsymbol{\beta}\sim\mathcal{N}\big(\hat{\boldsymbol{\beta}},\mathbf{A}^{-1}\big),
  \qquad
  \mathbf{A}=-\nabla^{2}\mathcal{L}
  =\mathbf{X}^{\top}\mathbf{W}\mathbf{X}+\tau^{-2}\mathbf{I}_{\rm pen},
  \qquad W_{ii}=w_iP_i(1-P_i),
  \label{eq:laplace}
\end{equation}
with $\mathbf X$ the matrix whose rows are the $\mathbf x_i$, $\mathbf I_{\rm pen}$ the
identity with a zero in the place of the constant, which is not penalised, and $P_i$
evaluated at $\hat{\boldsymbol\beta}$. The entry $W_{ii}$ is the weight of unit $i$
times the variance of its Bernoulli label. Since the
weights of a configuration sum to one, the width of $\boldsymbol{\beta}$ reflects the
number of configurations and not the number of units, and wherever the model is scored
out of fold below, all units of a configuration are held out together. No extra
quantity is fitted, because $\mathbf{A}$ is already formed by the Newton step. A query
$\mathbf{x}_*$ then has
$\eta_*\sim\mathcal{N}(\mathbf{x}_*^{\top}\hat{\boldsymbol{\beta}},s_*^2)$ with
$s_*^{2}=\mathbf{x}_*^{\top}\mathbf{A}^{-1}\mathbf{x}_*$, and $s_*$ grows as the
query moves away from the configurations the fit saw.

\paragraph{Prior width by evidence maximisation.} $\tau$ is the one hyperparameter
of the model, and the data fix it. The evidence is the integral of $e^{\mathcal L}$ of
\eqref{eq:oracle-cost} over $\boldsymbol\beta$, a function of $\tau$ alone, and $\tau$
is set to its maximiser \cite{neal1996}. Alternating the Newton solve with
\begin{equation}
  \gamma=p-\tau^{-2}\,\mathrm{tr}\,\mathbf{A}^{-1}_{\rm pen},\qquad
  \tau^{2}\leftarrow\lVert\hat{\boldsymbol{\beta}}_{\rm pen}\rVert^{2}/\gamma
  \label{eq:evidence}
\end{equation}
converges in a few passes and uses no held-out data. $\gamma$ is the number of
well-determined parameters of \cite{mackay1992}. The posterior variance of the $j$th
penalised coefficient is $[\mathbf{A}^{-1}]_{jj}$ and its prior variance is $\tau^2$,
so $1-\tau^{-2}[\mathbf{A}^{-1}]_{jj}$ is the fraction by which the data have
narrowed that coefficient, $0$ where the prior alone sets it and $1$ where the data
do, and $\gamma$ is the sum of these fractions over the penalised coefficients. The
result is that the data determine about half of the penalised coefficients and the
prior holds the rest near zero.

This is the Bayesian form of the redundancy of Section~\ref{sec:redundancy}, and the
two agree. A design matrix whose columns are several descriptions of the same geometry
supports only part of its nominal dimension. The unique shares say this one quantity
at a time, and the effective parameter count says it in aggregate. The same evidence
fixed point with one prior scale per correlated family of inputs, automatic relevance
determination in the sense of \cite{neal1996}, ranks the peak principal curvature and
the field-line geodesic torsion well ahead of the rest, in agreement with the unique
share.

\paragraph{Posterior predictive probability.} Everything the model returns for a new
equilibrium is a posterior expectation. A query is a new unit. The vector
$\mathbf x_*=(1,\mathbf u_*,\mathbf g_*)$ holds the quantities and design inputs of the
equilibrium in question and the box asked about, and $y_*$ is its unobserved label.
The quantity behind \eqref{eq:oracle} is then the posterior predictive probability,
\begin{equation}
  P(y_*=1\mid\mathbf x_*,\mathcal D)=\int\frac{1}{1+e^{-\mathbf x_*^{\top}\boldsymbol\beta}}
  \,\mathcal N\big(\boldsymbol\beta;\hat{\boldsymbol\beta},\mathbf A^{-1}\big)\,
  \mathrm d\boldsymbol\beta
  \;\approx\;\Big[1+\exp\Big(-\tfrac{\mathbf x_*^{\top}\hat{\boldsymbol\beta}}
  {\sqrt{1+\pi s_*^2/8}}\Big)\Big]^{-1},
  \label{eq:predictive}
\end{equation}
the logistic averaged over the coefficients the data leave plausible, with
$\mathcal D$ the labelled units. The closed form is the standard probit approximation
to the integral \cite{spiegelhalter1990,mackay1992class}.

\begin{figure}[ht]
\centering
\includegraphics[width=\textwidth]{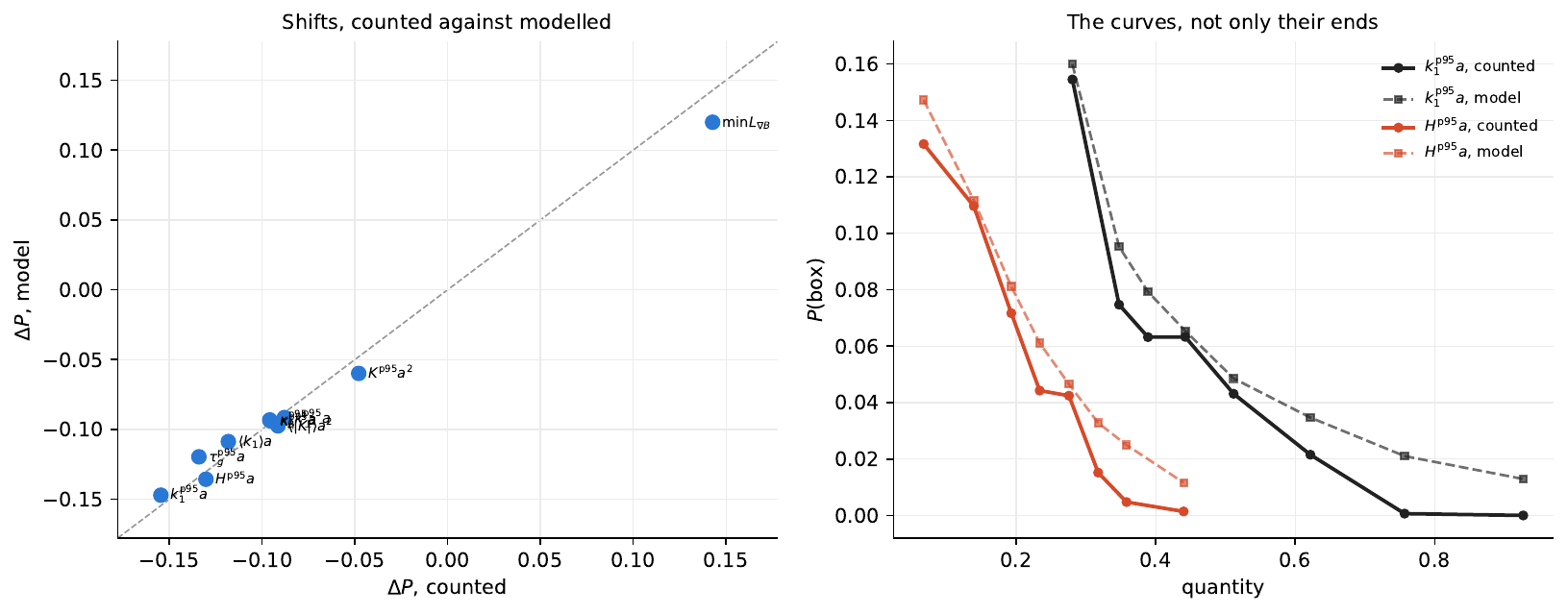}
\caption{Left: the shift $\Delta P$ of Table~\ref{tab:deltap} for the \NOracleQ\
leading quantities, counted against modelled, the model evaluated on configurations
held out of its fit. Right: the full curves for the two largest, showing that the
agreement is not confined to the end bands.}
\label{fig:oracle}
\end{figure}

\paragraph{The model reproduces the counted probabilities.} Three checks compare the
model with the counts. The first is the clearance plane. Averaged over the population
at the field-error threshold of Section~\ref{sec:achieved}, the model reproduces the
counted probability of Figure~\ref{fig:plane} over the plane of the two clearances,
and its largest differences lie where the counted plane follows the requested
coil--coil clearances of the campaigns. The second is the shifts of
Table~\ref{tab:deltap}. Counted, as in Section~\ref{sec:relevance}, the probability
of a band is the weighted fraction of its coil sets inside the set-A box. Modelled, it
is the mean of $P_i$ from \eqref{eq:oracle} at the set-A box over the same coil sets,
with the same weights, each evaluated with a model fitted without its configuration.
This is \eqref{eq:onepred} estimated with the model in place of counting.
Figure~\ref{fig:oracle} shows that the modelled shifts reproduce the counted shifts of
the leading quantities, with every sign preserved, along the whole curves and not
only at their ends. Two estimators with different assumptions giving the same answer
is the evidence that neither is an artefact of its own construction. The third check
scores the units themselves, out of fold. With all units of a configuration held out
together, the model's $P$ orders the held-out units at an AUC of $\AucTierTwo$. The
AUC, the area under the receiver operating characteristic curve \cite{hanley1982}, is
the fraction of pairs of one unit with $y=1$ and one with $y=0$ in which the model
assigns the larger $P$ to the first,
\begin{equation}
  \mathrm{AUC}=\frac{1}{n_1 n_0}\sum_{i:\,y_i=1}\;\sum_{j:\,y_j=0}
  \Big[\mathbb 1(P_i>P_j)+\tfrac12\,\mathbb 1(P_i=P_j)\Big],
  \label{eq:auc}
\end{equation}
with $n_1$ and $n_0$ the numbers of units of each label. A value of $1/2$ is a random
ordering and $1$ a perfect one. The AUC measures the ordering of the units and not the
level of $P$, which the two checks above cover.

\begin{figure}[ht]
\centering
\includegraphics[width=\textwidth]{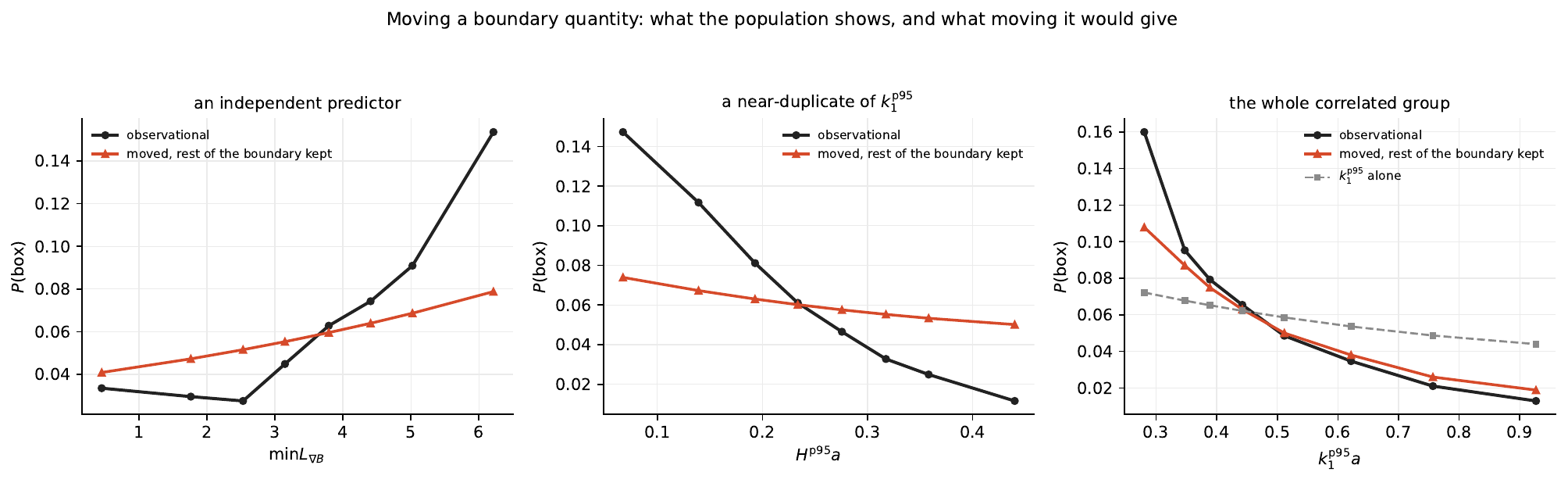}
\caption{Attainment against one quantity, read two ways. Black: the counted curve,
in which the configurations of each band differ in everything correlated with the
banding quantity. Red: that quantity set to each band value for every
configuration, the rest of each boundary unchanged. Left, a quantity with no close
correlate. Centre, one at $\rho=\CeterisDuplicateRho$ with $k_1^{\rm p95}$, where the
question has no answer in this dataset. Right, the \NCluster\ quantities correlated
with $k_1^{\rm p95}$ above $\ClusterRho$ moved together, with $k_1^{\rm p95}$ alone in
grey.}
\label{fig:ceteris}
\end{figure}

\paragraph{Observed dependence versus partial dependence.} The curves of
Section~\ref{sec:results} are \eqref{eq:onepred}. At a band value $x_j$, the
probability is averaged over the other quantities as they occur together with $x_j$ in
the population,
\begin{equation}
  P\big(\text{box}\mid X_j=x_j\big)=\int P\big(\text{box}\mid x_j,x_{-j}\big)\,
  p(x_{-j}\mid x_j)\,\mathrm{d}x_{-j},
  \label{eq:obs}
\end{equation}
and Figure~\ref{fig:oracle} has shown that the model reproduces this quantity when
its predictions are averaged over the same configurations. The model can also be
asked a question the population cannot answer, namely what happens when $X_j$ alone
is set to $x_j$ and the rest of each equilibrium is left as it is,
\begin{equation}
  \bar P_j(x_j)=\int P\big(\text{box}\mid x_j,x_{-j}\big)\,p(x_{-j})\,\mathrm{d}x_{-j}
  \;\approx\;\frac1N\sum_{i=1}^{N}P\big(\text{box}\mid x_j,\,x_{-j,i}\big),
  \label{eq:pd}
\end{equation}
the partial dependence of \cite{friedman2001}, estimated by setting $X_j$ to $x_j$ in
every configuration and averaging the model over them. The two differ only in the
density over the other quantities. In \eqref{eq:obs} it is $p(x_{-j}\mid x_j)$, which
keeps the correlations of the population, so moving along $x_j$ moves everything
correlated with it. In \eqref{eq:pd} it is $p(x_{-j})$, which removes them, so only
$x_j$ moves. The first is what a population shows. The second is what a stage-one
optimisation that changes one quantity and holds the others would obtain, and it is
the reason Figure~\ref{fig:ceteris} is reported in addition to
Figure~\ref{fig:oracle}.

Figure~\ref{fig:ceteris} shows that moving one quantity alone retains only part of the
shift the population shows, and how much depends on what is moved. For
$\min L_{\nabla B}$, which has no close correlate among the others, a substantial part
of the shift remains. For $H^{\rm p95}$ almost nothing remains, and its coefficient is
indistinguishable from zero. The reason is that no equilibrium in the dataset has a
low $H^{\rm p95}$ together with a high $k_1^{\rm p95}$, so \eqref{eq:pd} asks about a
region holding no configurations and the model answers by extrapolating. This is not
a statement that the mean curvature does not matter. Moving instead the whole group
of quantities correlated with $k_1^{\rm p95}$ retains most of the shift, far more
than moving $k_1^{\rm p95}$ alone. For quantities that do not vary independently,
moving the group is the meaningful version of the question.

The practical consequence for stage one follows. The shifts of
Table~\ref{tab:deltap} are what the population shows, and they are an upper bound on
what changing a single quantity would deliver. Where a quantity is entangled with
others, the design must move the group, and \eqref{eq:pd} with the group moved
together is the quantity to consult.

\paragraph{Differentiability and use in stage one.} Because the model is a function
of the equilibrium alone, it can enter a stage-one optimisation as a cost term. Its
gradient with respect to the Fourier coefficients $\mathbf c=(R_{mn},Z_{mn})$ of the
boundary follows by the chain rule through the quantities,
\begin{equation}
  \frac{\partial\eta}{\partial\mathbf c}=\sum_{j}\frac{\beta_j}{\sigma_j}\,
  \frac{\partial x_j}{\partial\mathbf c},\qquad
  \frac{\partial P}{\partial\mathbf c}=P(1-P)\,\frac{\partial\eta}{\partial\mathbf c},
  \label{eq:chain}
\end{equation}
with $\sigma_j$ the standard deviation by which the $j$th quantity was standardised.
The two gradients have the same direction and differ by the factor $P(1-P)$, which is
at most $1/4$, at $P=1/2$, tends to zero as $P$ approaches $0$ or $1$, and is small at
the low probabilities typical of this dataset. A cost written in $P$ therefore has its
smallest gradient on the configurations with the lowest probability of attainment,
the ones an optimisation needs to move most, whereas the gradient of $\eta$ carries
no such factor. This is the reason for writing the cost as a function of the log-odds
$\eta$ rather than of $P$. In \eqref{eq:chain} the factors $\beta_j/\sigma_j$ are
fixed once the model is fitted. What changes from one equilibrium to another is
$\partial x_j/\partial\mathbf c$, the derivative of each quantity with respect to the
harmonics. For the surface quantities of Table~\ref{tab:features}, the curvatures and
the concavity measures, this derivative is exact. They are algebraic functions of the
harmonics through the geometry of Appendix~\ref{app:geometry}, and automatic
differentiation of that geometry gives it to machine precision. For the equilibrium
quantities, the rotational transform, the mirror ratios, the vacuum well, the QI
residual, the field-line geometry and the magnetic-axis quantities, the derivative
passes through the equilibrium solve, which a stage-one code built on automatic
differentiation, such as DESC, can supply. The model is therefore differentiable with
respect to the boundary, exactly and at the cost of one chain rule, as a stage-one
cost term requires. The latent spread $s_*$ of \eqref{eq:laplace} grows as an
optimisation moves an equilibrium away from the configurations the fit has seen, and
should be monitored alongside $\eta$. A large $s_*$ means the model is being asked
outside its population and its answer is an extrapolation.

\paragraph{Five published configurations.} As a test outside the dataset we ran stage
two on five vacuum configurations, precise QI at $\nfp=2$ and $3$
\cite{goodman2023constructing}, precise QA and precise QH \cite{landremanpaul2022}
and the W7-X standard configuration \cite{geiger2015w7x}, at requirements inside the
campaign grid, two values of each clearance in all four combinations, the curvature
limit of set A, two length headrooms and two or three coil counts per configuration,
\NInsideRuns\ runs in all with the optimiser settings of the campaigns except the
shape of the initial coils (Appendix~\ref{app:inside-scan}). Each run is one case. The model is queried at the
run's requested clearances, field-error threshold, $n_c$, budget and $\nfp$, and its
probability is compared with whether the run's coil set lies inside that box. The
equilibrium quantities of the five boundaries are computed as for the dataset. The two
inputs that are undefined or not comparable across devices, the QI residual of QA and
QH and the field strength on the axis, enter at the training mean.

Table~\ref{tab:published} gives the result in two respects, ordering and level. In
ordering, a run whose coil set lies inside its box receives a larger $P$ than one
whose coil set does not in most pairs of runs, over all runs and within each
configuration, and the observed and the modelled rates order the five configurations
alike. In level, the modelled rate, the mean of $P$ over the runs of a configuration,
is below the observed rate, the fraction of those runs with the coil set inside the
box, in all five configurations and by a large factor over all runs. The queries lie
inside the campaign grid and $s_*$ does not flag them, so the shortfall is not an
extrapolation in the inputs. These configurations differ from the dataset population
in something the inputs do not carry. In short, the model transfers as a ranking and
not as a calibration. Outside its population the order of its probabilities is
reliable, their value is not.

\begin{table}[ht]
\centering
\caption{The model on \NInsideRuns\ stage-two runs of five published vacuum
configurations at requirements inside the campaign grid, each run at its own
requested clearances and
$\langle|\mathbf B\cdot\mathbf n|/|\mathbf B|\rangle\le5\times10^{-3}$, length
budgets per coil $\InsideBudgetMin$--$\InsideBudgetMax$ for every configuration.
Rows in order of the observed success rate, the fraction of runs inside their box.
For each configuration the coil counts of its runs, the number of runs, the
observed rate, the mean modelled probability, and the AUC of the model among its
runs where both outcomes occur.}
\label{tab:published}
\small
\begin{tabular}{l c c c c c c}
\toprule
configuration & $\nfp$ & $n_c$ & runs & observed & mean $P$ & AUC \\
\midrule
precise QH & 4 & 5, 6 & 16 & 1.00 & 0.35 & --- \\
precise QA & 2 & 6--8 & 24 & 0.75 & 0.47 & 0.83 \\
W7-X standard & 5 & 5, 6 & 16 & 0.62 & 0.13 & 0.73 \\
precise QI, $\nfp=2$ & 2 & 7, 8 & 16 & 0.38 & 0.21 & 0.82 \\
precise QI, $\nfp=3$ & 3 & 5--7 & 24 & 0.17 & 0.09 & 0.79 \\
\midrule
pooled & & & 96 & 0.56 & 0.25 & 0.83 \\
\bottomrule
\end{tabular}

\end{table}

\section{Design takeaways}\label{sec:guidance}
The probabilities of Section~\ref{sec:results} answer concrete design questions. The
first is which periodicity and coil count to adopt, a choice made before any boundary
exists. The second follows once those are fixed and a clearance requirement is set:
what should one look for in the boundary? The answers do two things that the preceding
sections do not. They connect the differential-geometric quantities of
Section~\ref{sec:features}, which are abstract on their own, to large-scale design
points, a periodicity, a coil count and a clearance requirement, and so give a route
from a design point to a geometric understanding of what limits it. And they state
quantitative thresholds on those quantities. Each quantity is a cheap stage-one proxy,
computable from the fixed-boundary equilibrium alone, and a threshold on it can be
targeted or penalised during stage-one optimisation to steer the boundary towards
feasibility at that design point.

\paragraph{Which periodicity, and how many coils per half period?}
Attainment rises steeply with the number of base coils per half period up to seven
and flattens beyond, and it falls with periodicity. Table~\ref{tab:choice} gives the
attainment of each requirement level over the grid of periodicity and coil count, and
it shows that the best periodicity depends on the coil count. At five coils per half
period three field periods is the best choice and two field periods the worst. At
seven coils two field periods is the most forgiving design point in the dataset at the
set-A and tight levels, and its margin widens as the requirement tightens. The reason
is geometric. A low periodicity has the widest half period to cover, so at fixed $n_c$
each coil carries the most toroidal angle, and each coil added shortens it and relaxes
its curvature. Two field periods therefore gains the most from the sixth and seventh
coil of any periodicity. Five field periods is the opposite case. Its attainment
changes little with the coil count at any level, so coils are not what limits it and
adding them is wasted. Counted over the whole device, which carries $2\nfp n_c$ coils,
the same choice is favoured twice. The best cell, two field periods with seven coils
per half period, needs 28 coils, against 50 for five field periods with five. That a
low periodicity economises on coils for this reason is the argument behind the
single-field-period QI configuration of Jorge \emph{et al.}~\cite{jorge2022qi}.

\begin{table}[htbp]
\centering
\begin{tabular}{c rrr rrr rrr}
\toprule
 & \multicolumn{3}{c}{loose} & \multicolumn{3}{c}{set A}
 & \multicolumn{3}{c}{tight} \\
\cmidrule(lr){2-4}\cmidrule(lr){5-7}\cmidrule(lr){8-10}
$\nfp$ & 5 & 6 & 7 & 5 & 6 & 7 & 5 & 6 & 7 \\
\midrule
2 & 1.3 & 9.6 & 28.6 & 0.8 & 7.3 & 18.2 & 0.4 & 4.1 & 8.7 \\
3 & 23.3 & 31.6 & 34.4 & 3.8 & 5.2 & 8.4 & 0.3 & 0.3 & 0.5 \\
4 & 20.1 & 25.3 & 29.6 & 1.4 & 2.7 & 3.3 & 0.1 & 0.1 & 0.1 \\
5 & 12.3 & 14.4 & 14.2 & 2.8 & 3.0 & 2.5 & 0.1 & 0.1 & 0.1 \\
\bottomrule
\end{tabular}

\caption{Attainment (\%) of the three requirement levels of
Figure~\ref{fig:curves}, over field periodicity and the number of coils per half
period, among coil sets with $\kappa a\le\KappaCut$ and $L_{\rm norm}\le\LnormCut$. Each column
group is one requirement level; the sub-columns are $n_c = 5$, $6$, $7$. The
comparison is matched: all \NConfigs{} configurations are present at each of the three coil
counts, with $125$--$1604$ of them per cell.}
\label{tab:choice}
\end{table}

\begin{figure}[htbp]
\centering
\includegraphics[width=0.6\textwidth]{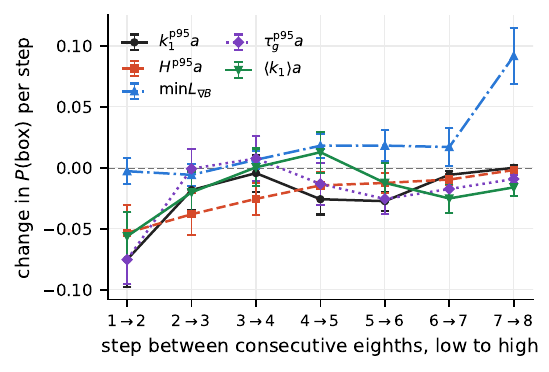}\\[6pt]
{\small\begin{tabular}{lrrrrrrrr}
\toprule
 & 1 & 2 & 3 & 4 & 5 & 6 & 7 & 8 \\
\midrule
$k_1^{\rm p95}a$ & $0.324$ & $0.375$ & $0.432$ & $0.514$ & $0.624$ & $0.75$ & $0.902$ & $2.86$ \\
$H^{\rm p95}a$ & $0.111$ & $0.17$ & $0.215$ & $0.255$ & $0.296$ & $0.339$ & $0.429$ & $1.41$ \\
$\min L_{\nabla B}$ & $1.19$ & $2.18$ & $2.81$ & $3.43$ & $4.11$ & $4.67$ & $5.5$ & $13.9$ \\
$\tau_g^{\rm p95}a$ & $0.213$ & $0.244$ & $0.271$ & $0.304$ & $0.344$ & $0.399$ & $0.473$ & $0.926$ \\
$\langle k_1\rangle a$ & $0.056$ & $0.068$ & $0.0779$ & $0.0905$ & $0.108$ & $0.131$ & $0.156$ & $0.61$ \\
\bottomrule
\end{tabular}
}
\caption{Change in $P(\text{box})$ over one step between consecutive eighths of each
quantity, for the set-A box, and the upper edge of each eighth in the quantity's own
units. Bars are $\pm2$ standard errors over the boundaries in the two bins; a bar
crossing zero means the quantity is flat there.}
\label{fig:localslope}
\end{figure}

\paragraph{Which quantity matters where.} The shifts of Table~\ref{tab:deltap}
compare the extreme eighths of a quantity, an excursion across the whole population
that a designer rarely has available. The more useful question is local: standing at
some value of a quantity, what does the next step along it buy?
Figure~\ref{fig:localslope} gives the shift of each step between consecutive eighths,
together with the band edges in physical units. The answer depends on
where one stands. The curvature measures produce almost their whole shift at the low
end of their range and nothing at the high end. The magnetic-gradient scale length
does the opposite and produces most of its shift in its highest eighth. As guidance,
below $k_1^{\rm p95}a\approx0.38$ the curvature is the quantity to reduce. Above it
the curvature is largely spent and $\min L_{\nabla B}$ is the quantity to raise, with
most of its gain above $5.5$. No single $\Delta P$ can make this statement, and the
model of Section~\ref{sec:oracle} cannot make it either. With a linear log-odds the
gradient of $P$ with respect to every quantity carries the same factor $P(1-P)$, so
the ordering of the gradients is the same at every operating point. Only a
nonparametric estimate lets one quantity overtake another.

Two cautions apply. These are observational steps. Moving along one quantity carries
its correlates with it, so the figure answers the question ``if my boundary is milder
in the way the boundaries here differ'' and not ``if I change this one quantity while
keeping the others fixed''. For design this is arguably the right question, because a
boundary is not reshaped one invariant at a time and the covariation is in part a
property of the shapes themselves. But the gain credited to a step in curvature is
the gain from the whole group of quantities that travels with it. The controlled
counterpart, which moves one quantity and leaves the rest of each boundary as it is,
is Figure~\ref{fig:ceteris}. The second caution is that the top eighth of every
quantity is wide, so the last step is an average over a long stretch and nothing here
resolves where inside it the gain sits.

Fixing periodicity, coil count and requirement leaves a population small enough to
quote directly. For a few such design points the lists below give the baseline
attainment and, for the three or four quantities that raise it most, the attainment
among the configurations in the lowest or highest third of that quantity, with the
tercile edge in the quantity's own units and, in brackets, the factor by which it
exceeds the baseline. The thresholds are examples of what can be read from the
dataset at any design point. Each is an inequality on a quantity computable from the
fixed-boundary equilibrium, so it can be entered into a stage-one optimisation as a
constraint or a target in the form given. Whether an optimiser can satisfy it
together with its physics targets, and whether a boundary that does attains the
clearance at the rate counted here, which is an observational rate
(Section~\ref{sec:oracle}), is not claimed.

\paragraph{Four field periods, six coils per half period, $d_{cs}/a\ge0.83$ and
$d_{cc}/a\ge0.25$.} Baseline attainment $\RecBaselineNfpFourNcSixSetA\%$ over
\NConfigsNfpFour{} configurations.
\begin{itemize}\setlength\itemsep{0pt}
  \item $\min L_{\nabla B}$ above $3.79$: $8.3\%$ ($\times3.0$)
  \item $k_1^{\rm p95}a$ below $0.707$: $8.2\%$ ($\times3.0$)
  \item $\langle|K|\rangle a^2$ below $0.152$: $8.1\%$ ($\times3.0$)
  \item $\kappa_B^{\rm p95}a$ below $0.687$: $7.8\%$ ($\times2.8$)

\end{itemize}
Three times the baseline is available from boundary shape alone at this design point.

\paragraph{Two field periods, seven coils per half period, the same clearances.}
Baseline $\RecBaselineNfpTwoNcSevenSetA\%$ over \NConfigsNfpTwo{} configurations, the
most forgiving case in the dataset.
\begin{itemize}\setlength\itemsep{0pt}
  \item $H^{\rm p95}a$ below $0.19$: $36.5\%$ ($\times2.0$)
  \item $\tau_g^{\rm p95}a$ below $0.213$: $35.3\%$ ($\times1.9$)
  \item $\langle k_1\rangle a$ below $0.0574$: $32.3\%$ ($\times1.8$)
  \item $k_1^{\rm p95}a$ below $0.343$: $29.9\%$ ($\times1.6$)

\end{itemize}

\paragraph{Three field periods, five coils per half period, the same clearances.}
Baseline $\RecBaselineNfpThreeNcFiveSetA\%$ over \NConfigsNfpThree{} configurations.
\begin{itemize}\setlength\itemsep{0pt}
  \item $k_1^{\rm p95}a$ below $0.427$: $8.7\%$ ($\times2.3$)
  \item $\min L_{\nabla B}$ above $3.81$: $8.4\%$ ($\times2.2$)
  \item $H^{\rm p95}a$ below $0.157$: $7.7\%$ ($\times2.0$)
  \item $\tau_g^{\rm p95}a$ below $0.295$: $7.1\%$ ($\times1.9$)

\end{itemize}

\paragraph{Four field periods, five coils per half period, loose clearances
($d_{cs}/a\ge0.50$, $d_{cc}/a\ge0.15$).} Baseline
$\RecBaselineNfpFourNcFiveRelaxed\%$ over \NConfigsNfpFour{} configurations.
\begin{itemize}\setlength\itemsep{0pt}
  \item $\min L_{\nabla B}$ above $3.79$: $43.4\%$ ($\times2.2$)
  \item $k_1^{\rm p95}a$ below $0.707$: $42.0\%$ ($\times2.1$)
  \item $\langle|K|\rangle a^2$ below $0.152$: $41.2\%$ ($\times2.0$)
  \item $\kappa_B^{\rm p95}a$ below $0.687$: $40.7\%$ ($\times2.0$)

\end{itemize}

\paragraph{When the boundary cannot help.} Asking for $d_{cs}/a\ge1.00$ and
$d_{cc}/a\ge0.33$ at three field periods with seven coils leaves a baseline of
$\RecBaselineNfpThreeNcSevenDemanding\%$, and the best tercile of any single quantity
reaches only
\begin{itemize}\setlength\itemsep{0pt}
  \item $k_1^{\rm p95}a$ below $0.427$: $1.5\%$
  \item $\tau_g^{\rm p95}a$ below $0.295$: $1.4\%$
  \item $\kappa_B^{\rm p95}a$ below $0.28$: $1.3\%$
  \item $\langle|K|\rangle a^2$ below $0.102$: $1.3\%$

\end{itemize}
Past a certain demand the attainable set is small whatever the boundary looks like,
and the lever is the coil count or the requirement itself, not the plasma shape. The
same reading applies to set~C of Table~\ref{tab:families} in Figure~\ref{fig:plane}.

Two cautions on using these numbers. They are marginal statements. Each band includes
whatever that quantity is correlated with, and Section~\ref{sec:redundancy} shows how
much of each shift remains under conditioning. And they are probabilities over the
coil sets we generated with the optimiser and requirement grid of
Section~\ref{sec:dataset}, so a different coil-optimisation strategy would move them.

\section{Discussion and conclusions}\label{sec:discussion}
We have built a dataset of \NCoilSetsTotal\ filamentary coil sets for \NConfigs\
optimised QI equilibria of the ConStellaration dataset under \NConstraintSets\
engineering constraint sets, and used it to ask what a plasma boundary permits. The
achieved clearances, curvature, length and field error of the coil sets, together with
the geometry of the equilibria, form one joint distribution. Conditioning,
marginalising and joining its variables answers questions about relevance and
redundancy.

The contribution is at three levels. The analysis gives a statistical account of how
the geometry of an equilibrium supports coil feasibility. The design guidance turns
that account into thresholds on geometric quantities that a stage-one optimisation can
target. The model combines those quantities with the coil design and the requirement
into one differentiable probability of attainment.

What limits the attainable clearance is the sharpness of the boundary. The peak
principal and mean curvatures give the largest shifts, the field-line geodesic torsion
and normal curvature act in the same direction, and the magnetic-gradient scale length
carries information independent of the rest. This is consistent with a simple
geometric picture. Coils must follow the plasma at a prescribed stand-off, so a
surface that bends sharply forces either a close approach or strongly shaped coils.

This picture does not make any one curvature the deciding quantity, and our own
conditioning argues against such a reading. The leading predictors are curvature
measures, but Section~\ref{sec:redundancy} shows that most of what they carry is
shared. The mean principal curvature keeps almost none of its shift once the
field-line geodesic torsion is known, so in this population it is a proxy and not the
quantity that limits the coils. The predictor that survives conditioning best is the
peak principal curvature itself. Next is the minimum magnetic-gradient scale length, a
scale length of the field the boundary demands rather than a measure of the shape,
which keeps about a third of its shift once that curvature is known. No quantity we
measured is untouched by conditioning on another, and each design point of
Section~\ref{sec:guidance} needs three or four quantities together to move attainment
appreciably. This is the statistical counterpart of the observation of Landreman and
Boozer~\cite{LandremanBoozeer} that the efficiency with which a shape can be supported
is not a property of any single geometric feature. Obtained from \NConfigs\ equilibria
with an explicit coil optimisation rather than from the spectrum of a transfer matrix,
it reaches the same conclusion by an independent route. The practical consequence is
that a single shape scalar should not be expected to rank boundaries by how well they
can be coiled, which is why the guidance of Section~\ref{sec:guidance} is phrased as
bands of several quantities at a fixed design point rather than as one figure of
merit.

The two clearances limit attainment separately rather than trading off against each
other, so relaxing one buys little in the other. Attainment rises steeply with the
number of coils per half period up to seven, with little further gain beyond, and it
falls with periodicity. The order of the periodicities is not fixed, since at loose
clearances or few coils three field periods lead (Table~\ref{tab:choice}).

Several limitations of the dataset should be stated. The population is thin at
$\nfp=5$, where no predictor band reaches the minimum sample for a per-periodicity
estimate, so conclusions there rest on the pooled distribution. The boundaries carry
poloidal modes only up to $m=4$, and each is the output of a stage-one optimisation.
The generation of the dataset shaped the region of configuration space the analysis
sees, and the relations we report are relations within that region. We have checked
that they are not artefacts of how the boundaries were produced, in that they hold
within each generation pipeline separately, but the quantitative values would change
on a differently generated set of boundaries.

The method has its own weaknesses. The probabilities are over the coil sets our
optimiser produced under our requirement grid, three constraint families at a few
length budgets, and a different coil-optimisation strategy, or a different grid, would
move them. Because the estimates are fractions within bands, every conditional
statement costs sample. The two-variable conditioning of Section~\ref{sec:redundancy}
is near the limit of what \NConfigs\ configurations support, and a three-variable one
is beyond it. Finally, reading a probability off a band of one predictor is a marginal
statement that includes whatever that predictor is correlated with.

The model of Section~\ref{sec:oracle} fits the same probability as a function of the
whole equilibrium, of the coil design and of the clearance and field-error thresholds.
It reproduces the counted plane and shifts, ranks held-out units well, and can be
evaluated and differentiated with respect to the Fourier coefficients of a boundary,
which makes it a candidate proxy for coil feasibility inside a stage-one optimisation.
Tested on \NInsideRuns\ stage-two runs made for this purpose on five published
configurations, at requirements inside the campaign grid, the model ranks the runs and
the configurations well but underestimates the success rate of every configuration.
Outside its population a query is a rank, not a rate.

The dataset is released with the Cartesian coordinates of every coil and the Fourier
coefficients of coils and boundaries, so the joint distribution used here is one
choice among many that can be assembled from it. A natural next step is to turn the
leading quantities into stage-one objectives and ask whether boundaries optimised
against them do in fact admit more clearance. This study can motivate that question
but not answer it, since every boundary here was optimised without reference to its
coils.

\section*{Acknowledgements}
We thank Eduardo Rodr\'iguez, Pedro F. Gil, J\k{e}drzej Walkowiak, Gabriel G. Plunk
and Michael Drevlak for useful and insightful discussions.

\section*{Funding}
This work has been supported by the German Federal Ministry of Research, Technology
and Space (BMFTR) as part of the funding programme `Fusion 2040 -- Research on the way
to the fusion power plant' under the funding code 13F1001A.

\section*{Data availability}
The dataset of coil sets, the boundary quantities and the code that reproduces every
figure and table will be published on Zenodo upon acceptance.

\appendix
\section{Evaluating the surface quantities}\label{app:geometry}
The normal curvatures of Section~\ref{sec:features} and the field-line geodesic
torsion are contractions of the two fundamental forms of the boundary, so they are
pointwise algebra on the grid, with no geometry reimplemented and no numerical
derivative of the field. With
$(E,F,G)=(\mathbf r_\varphi\!\cdot\mathbf r_\varphi,\;\mathbf r_\varphi\!\cdot\mathbf r_\theta,\;
\mathbf r_\theta\!\cdot\mathbf r_\theta)$ and
$(L,M,N)=\hat{\mathbf n}\cdot(\mathbf r_{\varphi\varphi},\mathbf r_{\varphi\theta},
\mathbf r_{\theta\theta})$, a tangent vector written in the surface basis as
$\mathbf v = v^\varphi\mathbf r_\varphi + v^\theta\mathbf r_\theta$ has the normal
curvature
\begin{equation}
  \kappa_n(\mathbf v) = \frac{\mathrm{II}(\mathbf v,\mathbf v)}{\mathrm{I}(\mathbf v,\mathbf v)}
  = \frac{L (v^\varphi)^2 + 2M v^\varphi v^\theta + N (v^\theta)^2}
         {E (v^\varphi)^2 + 2F v^\varphi v^\theta + G (v^\theta)^2},
  \label{eq:kappa-ratio}
\end{equation}
which is \eqref{eq:kappa-n} with the normalisation written out; it depends only on
the direction of $\mathbf v$. The two directions of \eqref{eq:directions} are
$(v^\varphi,v^\theta)=(0,1)$ for $\hat{\mathbf e}_\theta$ and $(1,-\lambda)$ with
$\lambda=F/G$ for $\hat{\mathbf e}_\perp$, the choice of $\lambda$ that makes
$\hat{\mathbf e}_\perp\!\cdot\mathbf r_\theta=F-\lambda G$ vanish. This gives
\begin{equation}
  \kappa_\theta = \frac{N}{G}, \qquad
  \kappa_\perp = \frac{L-2\lambda M+\lambda^2 N}{E-F^2/G}.
  \label{eq:kappa-EFG}
\end{equation}
Being orthogonal directions they satisfy $\kappa_\theta+\kappa_\perp=2H$, which we
use as a numerical check. The field-line geodesic torsion is the second fundamental
form on the unit field direction $\hat{\mathbf b}=\mathbf B/|\mathbf B|$ and its
co-normal $\hat{\mathbf g}=\hat{\mathbf n}\times\hat{\mathbf b}$,
\begin{equation}
  \tau_g = \mathrm{II}(\hat{\mathbf b},\hat{\mathbf g})
         = L\,b^\varphi g^\varphi + M\,(b^\varphi g^\theta + b^\theta g^\varphi)
           + N\,b^\theta g^\theta ,
  \label{eq:taug}
\end{equation}
with the contravariant components obtained by inverting the first fundamental form,
$b^\varphi = [G\,(\hat{\mathbf b}\cdot\mathbf r_\varphi) - F\,(\hat{\mathbf b}\cdot\mathbf r_\theta)]/(EG-F^2)$,
$b^\theta = [E\,(\hat{\mathbf b}\cdot\mathbf r_\theta) - F\,(\hat{\mathbf b}\cdot\mathbf r_\varphi)]/(EG-F^2)$,
and likewise for $\hat{\mathbf g}$; $EG-F^2$ is the square of the area element and
does not vanish on the boundary.

Every quantity above is supplied by SIMSOPT \cite{simsopt2021} on one grid:

\begin{center}
\setlength{\tabcolsep}{9pt}
\renewcommand{\arraystretch}{1.25}
\begin{tabular}{l l}
  \toprule
  quantity & SIMSOPT call \\
  \midrule
  boundary surface & \texttt{SurfaceRZFourier}, from the harmonics or \texttt{from\_wout(wout, s=1)} \\
  $\mathbf r_\varphi$, $\mathbf r_\theta$ & \texttt{surface.gammadash1()}, \texttt{surface.gammadash2()} \\
  $\hat{\mathbf n}$ & \texttt{surface.unitnormal()} \\
  $E$, $F$, $G$ & \texttt{surface.first\_fund\_form()} \\
  $L$, $M$, $N$ & \texttt{surface.second\_fund\_form()} \\
  $H$, $K$, $k_1$, $k_2$ & \texttt{surface.surface\_curvatures()} \\
  area element $\mathrm{d}A$ & \texttt{norm(surface.normal())} \\
  $\mathbf B$ on the same points & \texttt{vmec\_compute\_geometry(vmec, s, theta, phi)} \\
  \bottomrule
\end{tabular}
\end{center}

\noindent
The sign of $\hat{\mathbf n}$ is fixed per configuration to the outward one, by the
sign of the area-weighted mean of $H$; under that convention a convex torus has
$H<0$ and $\kappa_\theta>0$ marks an inward indentation, as used throughout. The
reductions \eqref{eq:reductions} are then taken with $\mathrm{d}A$ as weights.

\section{Estimation}\label{app:estimation}
Every probability is weighted so that each \emph{configuration} carries equal mass.
Some campaigns cover $\nfp=4,5$ only, so those configurations contribute $1.3\times$
more coil sets than the rest, and a pooled probability over coil sets would otherwise
be a statement about our campaign mix. The coil sets built on one boundary are not
independent observations, so the effective sample throughout is the \NConfigs{}
configurations rather than the \NCoilSets{} rows inside the ceilings of
Section~\ref{sec:methods}. Every probability is in addition an
average over the constraint sets of Table~\ref{tab:families}, weighted as we
happened to run them. For the model of Section~\ref{sec:oracle} every coil set enters
\NOracleRep\ times at random boxes, with $c_1$ uniform in $0.4$--$1.2$, $c_2$ uniform in
$0.1$--$0.6$ and $t_b$ log-uniform in $2\times10^{-3}$--$10^{-2}$, and with its weight divided
by the number of boxes so that a configuration still carries unit mass; all units of
a configuration are held out of fold together.

$\Delta P$ of \eqref{eq:deltaP-int} is estimated with $\alpha=1/8$. The coil sets are divided into eight bins holding
equal numbers of them, each bin reports the configuration-weighted fraction of its
coil sets that meet the box, and $\Delta P$ is the difference between the last bin and
the first,
\begin{equation}
  \Delta P = P\big(\text{box}\mid X\ \text{in its highest eighth}\big)
           - P\big(\text{box}\mid X\ \text{in its lowest eighth}\big).
  \label{eq:deltaP}
\end{equation}
A bin resting on too few configurations is dropped rather than drawn: fewer than 40
for Figure~\ref{fig:curves}, and fewer than 25 for Figure~\ref{fig:bynfp}, where
conditioning on periodicity leaves fewer in each.

The conditional contrast \eqref{eq:deltaP-cond} is estimated the same way inside each
band of $Z$. Because conditioning costs sample, this uses five bands of $X$ within four
of $Z$ rather than eight; a continuous $Z$ is stratified into quantile bands and a
discrete one ($\nfp$, $n_c$) is taken by value. The bands of $X$ are re-cut inside each
band of $Z$, not inherited from the marginal. The median in \eqref{eq:unique} is then
taken over the three or four band values, a median rather than a mean because a single
thin band would otherwise drag the summary. A cell resting on fewer than 60
configurations is not estimated, and the number of configurations per cell is reported
in Figure~\ref{fig:conditional} rather than assumed.

The conditioners $\mathcal{Z}$ of \eqref{eq:unique} are chosen by walking the predictors
in order of decreasing $|\Delta P|$ at the set-A box and keeping a quantity when its
shift is at least $1.2$ times the unconditional probability of the box, $\CondDPFloor$
here, and its Spearman correlation with every quantity already kept, ranks taken
within each $\nfp$, is below $0.6$. This leaves \NCondZ\ quantities, \CondList,
together with $\nfp$ and $n_c$.

\section{Constraint sets}\label{app:sets}
\begin{table}[ht]
\centering
\caption{The \NConstraintSets{} constraint sets: minimum coil--surface and coil--coil
distance and maximum curvature in units of the minor radius, length headroom ltr,
numbers of base coils per half period $n_c$ and periodicities covered. One row is one
combination of clearance, curvature and length budget; each was run at the coil counts
listed, giving \NCampaigns{} campaigns in all.}
\label{tab:sets}
\small
\begin{tabular}{llll l l}
\toprule
$d_{cs}/a$ & $d_{cc}/a$ & $k_{\max}a$ & ltr & $n_c$ & $n_{fp}$ \\
\midrule
0.83 & 0.17 & 3 & 0.7 & 5, 6 & 2--5 \\
0.83 & 0.17 & 3 & 0.6 & 5, 6 & 2--5 \\
0.83 & 0.25 & 2.5 & 0.9 & 5, 6 & 2--5 \\
0.83 & 0.25 & 2.5 & 0.6 & 5, 6 & 2--5 \\
0.83 & 0.25 & 3 & 0.9 & 5, 6, 7, 8 & 2--5 \\
0.83 & 0.25 & 3 & 0.8 & 5, 6, 7 & 4--5 \\
0.83 & 0.25 & 3 & 0.7 & 5, 6, 7, 8 & 2--5 \\
0.83 & 0.25 & 3 & 0.6 & 5, 6, 7, 8 & 4--5 \\
0.83 & 0.25 & 3 & 0.5 & 5, 6, 7, 8 & 4--5 \\
0.83 & 0.25 & 3.5 & 0.9 & 5, 6 & 2--5 \\
0.83 & 0.25 & 3.5 & 0.6 & 5, 6 & 2--5 \\
0.83 & 0.25 & 4 & 0.9 & 5, 6 & 2--5 \\
0.83 & 0.25 & 4 & 0.6 & 5, 6 & 2--5 \\
0.83 & 0.33 & 3 & 0.7 & 5, 6, 7 & 2--5 \\
1.00 & 0.17 & 3 & 0.9 & 4 & 2--5 \\
1.00 & 0.17 & 3 & 0.8 & 4 & 2--5 \\
1.00 & 0.17 & 3 & 0.7 & 4, 5, 6, 7, 8 & 2--5 \\
1.00 & 0.17 & 3 & 0.6 & 4 & 2--5 \\
1.00 & 0.25 & 3 & 0.7 & 5, 6 & 2--5 \\
1.00 & 0.25 & 3 & 0.6 & 5, 6 & 2--5 \\
1.00 & 0.33 & 3 & 0.7 & 5, 6, 7 & 2--5 \\
1.17 & 0.25 & 3 & 0.7 & 5, 6, 7 & 2--5 \\
1.17 & 0.33 & 2 & 0.8 & 5, 6, 7, 8 & 2--5 \\
1.17 & 0.33 & 2 & 0.7 & 5, 6, 7, 8 & 2--5 \\
1.17 & 0.33 & 2 & 0.6 & 5, 6, 7 & 2--5 \\
1.17 & 0.33 & 3 & 0.7 & 5, 6, 7 & 2--5 \\
\bottomrule
\end{tabular}

\end{table}

\section{Requirements of the published-configuration test}\label{app:inside-scan}

Table~\ref{tab:inside-scan} lists the requirements of the stage-two runs on the five
published configurations of Section~\ref{sec:oracle}. Every configuration is run at
every combination of the two coil--surface clearances, the two coil--coil clearances
and the two length headrooms, at each of its coil counts. Table~\ref{tab:published}
gives the coil counts and the number of runs of each configuration. The curvature
limit and the field-error threshold are those of set~A. The initial coils follow the
magnetic axis and take the shape of the plasma cross-section up to its triangularity,
where the campaigns start from circular coils. The length budget per coil enters the
model as the target length of each run, so the different starting coils do not change
the model input.

\begin{table}[ht]
\centering
\caption{Requirements of the \NInsideRuns\ stage-two runs on the five published
configurations. Every configuration is run at all combinations of these values.}
\label{tab:inside-scan}
\small
\begin{tabular}{ll}
\toprule
requirement & values \\
\midrule
$d_{cs}/a$ & 0.83, 1.00 \\
$d_{cc}/a$ & 0.17, 0.25 \\
$k_{\max}a$ & 3 \\
length headroom ltr & 0.5, 0.9 \\
$\langle|\mathbf B\cdot\mathbf n|/|\mathbf B|\rangle$ & $\le 5\times10^{-3}$ \\
\bottomrule
\end{tabular}

\end{table}

\FloatBarrier
\bibliographystyle{unsrtnat}
\bibliography{refs}
\end{document}